\documentclass[aps,prl,reprint,twocolumn,10pt,longbibliography,nofootinbib,floatfix]{revtex4-2}
\usepackage{amsmath,amssymb,graphicx,booktabs,bm}
\usepackage{xcolor}
\usepackage[group-separator={,}]{siunitx}
\usepackage[colorlinks=true,linkcolor=blue,citecolor=blue,urlcolor=blue]{hyperref}

\newcommand{\Drec}{D_{\rm rec}}
\newcommand{\cC}{\mathcal{C}}
\newcommand{\cG}{\mathcal{G}}
\newcommand{\cF}{\mathcal{F}}
\newcommand{\cB}{\mathcal{S}}
\newcommand{\Kbar}{\bar K}
\newcommand{\Tr}{\operatorname{Tr}}
\newcommand{\Log}{\operatorname{Log}}
\renewcommand{\arraystretch}{1.15}

\hypersetup{pdftitle={Structure constants in conformal field theories from entanglement bootstrap},pdfauthor={Joydeep Naskar}}
\begin{document}
\raggedbottom
\clubpenalty=10000
\widowpenalty=10000
\displaywidowpenalty=10000
\title{Structure constants in conformal field theories from entanglement bootstrap}
\author{Joydeep Naskar}
\email{joydeepnaskar@bimsa.cn}
\affiliation{Beijing Institute of Mathematical Sciences and Applications, Huaibei Town, Huairou District, Beijing 101408, China}
\begin{abstract}
We show how to estimate operator product expansion (OPE) coefficients of a conformal field theory (CFT) from a single critical ground state. Using the entanglement bootstrap, we reconstruct the dilatation operator from the modular Hamiltonians of spherical caps and compute matrix elements of microscopic densities between its eigenstates. For the three-dimensional Ising, $O(2)$ and $O(3)$ Wilson--Fisher CFTs on the fuzzy sphere, the leading scalar and current estimates agree at the percent level with those obtained from Hamiltonian eigenstates at the same size.
\end{abstract}
\maketitle
\setcounter{secnumdepth}{3}

\section{Introduction}
A conformal field theory (CFT) is specified by its operator spectrum, namely the scaling dimensions and spins, and by its structure constants, i.e., the coefficients of the operator product expansion (OPE). For the three-dimensional (3D) Ising, $O(2)$ and $O(3)$ Wilson--Fisher CFTs the conformal bootstrap determines both to high precision \cite{Rattazzi:2008pe,El-Showk:2012cjh,Kos:2016ysd,Simmons-Duffin:2016wlq,Chester:2019ifh,Chester:2020iyt,Poland:2018epd}. In radial quantization one can also extract scaling dimensions from energy gaps on the sphere and OPE coefficients from matrix elements of local operators between primary states \cite{Cardy:1984rp,Lao:2023zis}. The fuzzy sphere provides a regularization that preserves rotations exactly \cite{Zhu:2022gjc}. It has produced the spectrum and OPE coefficients of the 3D Ising CFT \cite{Zhu:2022gjc,Hu:2023xak,Lauchli:2025fii}, the data of many other CFTs \cite{Han:2023lky,Zhou:2023qfi,Yang:2025wqn,Guo:2025odn,He:2025ong,Taylor:2025odf,Dey:2025zgn,Dey:2026cso,Fan:2025bhc}, and conformal defects and boundaries \cite{Hu:2023ghk,Zhou:2024dbt}, while conformal generators built from the Hamiltonian density select approximate primary states \cite{Fardelli:2024qla,Fardelli:2026zas}. A review of these developments is given in Ref.~\cite{He:2026ong}.

The entanglement bootstrap starts from a different input. Given a ground state, it asks what physics one can recover from its reduced density matrices. In gapped phases this program derives the fusion rules of anyons from reduced density matrices \cite{Shi:2019mlt,Shi:2020rne} and related modular quantities give the chiral central charge \cite{Kim:2021gjx,Zou:2022nuj}. The approach has also been extended to critical states \cite{Lin:2023pvl,Li:2025czz}. Its basic object is the modular Hamiltonian, i.e., the negative logarithm of a reduced density matrix \cite{Li:2008kda,Peschel:2002yqj,Lauchli:2013jga,Cardy:2016fqc,Dalmonte:2017bzm,Giudici:2018izb,Kokail:2020opl}. In the vacuum of a CFT the modular Hamiltonian of a polar cap on the sphere is an integral of the energy density \cite{Bisognano:1975ih,Hislop:1981uh,Casini:2011kv}, and for CFTs in higher dimensions Refs.~\cite{Camasca:2026awd,Camasca:2026pmb} combined those of several caps into the dilatation, translation and special conformal generators. On the fuzzy sphere they used the reconstructed dilatation operator to obtain scaling dimensions, and the norm of the reconstructed special conformal generators to identify primary states, for the Ising CFT, the free scalar and the $O(2)$ and $O(3)$ Wilson--Fisher CFTs. The OPE coefficients, which together with the spectrum fix the CFT, remain to be obtained in this way.

In this work we extend the entanglement bootstrap to the computation of OPE coefficients. From a ground state $|0\rangle$ we construct the dilatation operator $\Drec$ using the modular Hamiltonians of polar caps. We obtain the low-lying states by diagonalizing $\Drec$ in a space generated by acting with microscopic densities on $|0\rangle$. Matrix elements of the same densities between these states give access to the OPE coefficients, much as in critical spin chains \cite{Koo:1993wz,Milsted:2017csn,Zou:2019dnc}. For instance, in the Ising CFT we estimate $f_{\sigma\sigma\epsilon}$ from a matrix element of the order-parameter density between the reconstructed states $|\sigma\rangle$ and $|\epsilon\rangle$. We apply this prescription to the 3D Ising, $O(2)$ and $O(3)$ Wilson--Fisher CFTs on the fuzzy sphere. For the leading scalar and current coefficients we find agreement at the percent level with estimates from Hamiltonian eigenstates at the same size. In some cases, both estimates differ substantially from the conformal bootstrap value.

For the stress tensor we must also distinguish the primary from a nearby descendant. In the Ising model we use the hemisphere modular Hamiltonian to construct an approximation to $\partial^2\epsilon$. Projecting it out brings the estimates of $|f_{\sigma\sigma T}|$ from three reconstructions into close agreement.

The organization of this paper is as follows. In Secs.~\ref{sec:drec} and \ref{sec:fuzzy} we construct the conformal generators from entanglement and implement the construction on the fuzzy sphere. Section~\ref{sec:ope} relates the resulting matrix elements to OPE coefficients. We present the results for scalars and the conserved current in Sec.~\ref{sec:3d} and discuss the stress tensor in Sec.~\ref{sec:stress}. We conclude in Sec.~\ref{sec:disc}. Appendices~\ref{app:impl} and \ref{app:mixing} give numerical details and analyze state mixing. Appendix~\ref{app:examples3d} includes the free complex scalar and the three-state Potts transition. Appendices~\ref{app:s4} and \ref{app:yl} treat the five-dimensional free scalar and the Yang--Lee theories in three and five dimensions, respectively.

\section{Conformal generators from entanglement}\label{sec:drec}
Let $|0\rangle$ be the ground state of a regulated $d$-dimensional CFT on the unit spatial sphere $S^{d-1}$. For a cap $A$ with complement $\bar A$, the reduced density matrix $\rho_A=\Tr_{\bar A}|0\rangle\langle0|$ defines the modular Hamiltonian $K_A=-\log\rho_A$ \cite{Li:2008kda,Peschel:2002yqj,Cardy:2016fqc,Dalmonte:2017bzm}. Following Refs.~\cite{Camasca:2026awd,Camasca:2026pmb}, we assume that its low-energy matrix elements admit the decomposition
\begin{equation}\label{eq:ansatz}
K_A=K_A^{\rm CFT}+K_A^{\rm UV},
\end{equation}
where $K_A^{\rm CFT}$ is the continuum modular Hamiltonian and $K_A^{\rm UV}$ contains ultraviolet (UV) contributions from short-distance entanglement across the edge $\partial A$.

The vacuum expectation value $\langle0|K_A|0\rangle$ is the entanglement entropy $S_A$. In 3D its leading divergence is proportional to the edge length $|\partial A|$ divided by the short-distance cutoff $\delta$ \cite{Bombelli:1986rw,Srednicki:1993im,Camasca:2026awd,Camasca:2026pmb}. Subtracting $S_A$ from $K_A$ changes only the coefficient of the identity. In general $K_A^{\rm UV}$ contains other operators localized along $\partial A$. Their diagonal matrix elements can shift the gaps, while their off-diagonal matrix elements can mix states even within a fixed symmetry sector.

For a nondegenerate level a small off-diagonal perturbation of the dilatation operator $D$ changes the eigenstate at first order and the eigenvalue only at second order (Appendix~\ref{app:mixing}). The matrix elements can therefore be sensitive to mixing even when its effect on the spectrum is small. We seek combinations of modular Hamiltonians that retain $D$ and cancel the leading edge contributions.

For a cap of angular radius $\theta$ centered along the unit vector $\hat e$, the bulk contribution to the vacuum modular Hamiltonian takes the form \cite{Bisognano:1975ih,Hislop:1981uh,Casini:2011kv}
\begin{equation}\label{eq:CHM}
K_A^{\rm CFT}=2\pi\int_A d\Omega\,
\frac{\hat e\cdot\hat n-\cos\theta}{\sin\theta}\,T_{00}+\mathrm{const}.
\end{equation}
Here $d\Omega$ is the volume element on the sphere, $\hat n$ is the radial unit vector at $\Omega$ and $T_{00}$ is the energy density with its vacuum expectation value subtracted.\footnote{For a conformally coupled scalar the modular Hamiltonian also contains a boundary term \cite{Herzog:2016bhv}. Its cancellation is discussed in Appendix~\ref{app:free}.} Over the whole sphere, the zeroth and first angular moments of $T_{00}$ give the conformal generators \cite{Fardelli:2024qla,Camasca:2026pmb},
\begin{equation}\label{eq:generators}
\begin{gathered}
D=\int d\Omega\,T_{00},\\
\Lambda_i\equiv\mathcal P_i+\mathcal K_i=2\int d\Omega\,\hat n_i T_{00}.
\end{gathered}
\end{equation}

Here $\mathcal P_i$ and $\mathcal K_i$ are the translation and special conformal generators. Under the state--operator correspondence, $\mathcal P_i$ raises the scaling dimension by one and $\mathcal K_i$ lowers it by one \cite{Cardy:1984rp,Poland:2018epd}. Since $\mathcal K_i$ annihilates a primary, $\Lambda_i$ acting on that primary gives its first descendant. This gives us a way to construct a descendant from a known primary when the spectrum alone does not distinguish it from a nearby state of the same spin.

To extend the integral in Eq.~\eqref{eq:CHM} to the whole sphere, consider the full modular Hamiltonian $\widehat K_A=K_A-K_{\bar A}$ \cite{Camasca:2026pmb}, with both terms acting on the full Hilbert space. In the Schmidt decomposition of $|0\rangle$ each term multiplies a Schmidt pair of weight $p$ by $-\log p$. Hence $\widehat K_A|0\rangle=0$. The complement is a cap of angular radius $\pi-\theta$ centered along $-\hat e$. Its weight has the opposite sign and its entropy equals $S_A$. Subtracting the two continuum expressions thus gives
\begin{equation}\label{eq:fullK}
\begin{aligned}
\widehat K_A^{\rm CFT}
&= 2\pi\int d\Omega\,
\frac{\hat e\cdot\hat n-\cos\theta}{\sin\theta}\,T_{00}\\
&=\frac{\pi}{\sin\theta}\,\hat e\cdot\boldsymbol\Lambda
-2\pi\cot\theta\,D.
\end{aligned}
\end{equation}
In Ref.~\cite{Camasca:2026pmb} the authors eliminated the vector term by combining two concentric caps. Here we average Eq.~\eqref{eq:fullK} over $\hat e$ at fixed $\theta$, leaving $-2\pi\cot\theta\,D$. At the hemisphere the coefficient of $D$ vanishes. Reversing $\hat e$ exchanges the two halves, so the odd part of the hemisphere modular Hamiltonian gives $\boldsymbol\Lambda$ directly,
\begin{equation}\label{eq:hemisphere-vector}
\frac{\widehat K_A^{\rm CFT}}{2}
=\frac{\pi}{2}\,\hat e\cdot\boldsymbol\Lambda.
\end{equation}

We can also isolate $D$ without evaluating the modular Hamiltonian of the complement. Averaging Eq.~\eqref{eq:CHM} over cap centers at fixed $\theta$ gives every point on the sphere the same weight. Up to a constant the result is $\mathcal V(\theta)D$, where \cite{Camasca:2026awd}
\begin{equation}\label{eq:bulk-weight}
\mathcal V(\theta)=\frac{2\pi}{\mathrm{Vol}(S^{d-1})\sin\theta}
\int_A d\Omega\,(\hat e\cdot\hat n-\cos\theta).
\end{equation}
Weighting the average by $\hat e_i$ similarly gives a multiple of $\Lambda_i$ \cite{Camasca:2026pmb}. In the regulated theory the leading edge operator also survives the uniform average. Its coefficient is proportional to the $(d-2)$-dimensional measure of $\partial A$. Since this measure and $\mathcal V(\theta)$ depend differently on $\theta$, we can combine caps of different radii to cancel the edge term while keeping the coefficient of $D$ fixed \cite{Camasca:2026awd}.

\section{Reconstruction on the fuzzy sphere}\label{sec:fuzzy}
The angular average in Sec.~\ref{sec:drec} can be performed exactly at finite size on the fuzzy sphere because the regularization preserves spatial rotations \cite{Zhu:2022gjc}. This allows us to reconstruct states of definite spin in the Ising model \cite{Zhu:2022gjc,Hu:2023xak,Lauchli:2025fii} and in models realizing the $O(2)$ and $O(3)$ Wilson--Fisher CFTs \cite{Han:2023lky,Guo:2025odn,Dey:2025zgn,Dey:2026cso}.

We consider fermions on a sphere of radius $R$ threaded by $N-1$ magnetic flux quanta and restrict them to the lowest Landau level \cite{Haldane:1983xm,Zhu:2022gjc}. Its $N$ orbitals transform in the spin-$(N-1)/2$ representation. Each orbital carries several flavors, and the models studied here contain $N$ fermions. At a critical point, the low-lying gaps approach $(v/R)\Delta$, where $\Delta$ is the scaling dimension of the corresponding operator and $v$ a model-dependent velocity \cite{Zhu:2022gjc}. The entanglement construction obtains $D$ from the ground state, with its normalization fixed by the cap geometry.

\subsection{Orbital caps and rotation averages}

An orbital with magnetic quantum number $m$ is concentrated near the polar angle $\theta'$ satisfying $\cos\theta'=2m/(N-1)$. Its width is of order the magnetic length $\ell_B=R\sqrt{2/(N-1)}$ (Appendix~\ref{app:impl}). A northern cap $A_l$ consists of the $l$ orbitals with largest $m$, including all their flavors. This orbital cut approximates a spatial cap whose edge is smeared over $\ell_B$. We assign its angular radius by matching the fraction of orbitals to the fraction of sphere area \cite{Camasca:2026awd,Camasca:2026pmb},
\begin{equation}\label{eq:cap-angle}
\cos\theta_l=1-\frac{2l}{N}.
\end{equation}
Tracing out the remaining orbitals gives $\rho_l$. To compute $K_l=-\log\rho_l$ we impose a floor $p_{\min}$ on the eigenvalues of $\rho_l$, replacing $p$ by $\max(p,p_{\min})$ before taking the logarithm. We extend $K_l$ to the full Hilbert space by tensoring it with the identity on the complementary orbitals.

Writing $\mathsf R(g)$ for the operator representing the rotation $g\in\mathrm{SO}(3)$, we average with normalized Haar measure $\int dg=1$,
\begin{equation}\label{eq:rotation-average}
\Kbar(\theta_l)=\int dg\,\mathsf R(g)K_l\mathsf R(g)^\dagger.
\end{equation}
The average commutes with every rotation. By Schur's lemma it does not connect different spins or magnetic components. It can mix distinct multiplets of the same spin, with a mixing matrix independent of the magnetic quantum number.

\subsection{Full modular and three-cap reconstructions}\label{sec:fullmod}

We first consider how to reconstruct $D$ from the full modular Hamiltonian. The complement of $A_l$ consists of the $N-l$ southernmost orbitals. A rotation maps it to $A_{N-l}$, so their modular Hamiltonians have the same rotation average. With $\theta_{N-l}=\pi-\theta_l$, Eq.~\eqref{eq:fullK} gives the reconstruction we call scheme $\cF$,
\begin{equation}\label{eq:fullrec}
\Drec^{\cF}(l)=
\frac{\Kbar(\theta_l)-\Kbar(\theta_{N-l})}
     {-2\pi\cot\theta_l},\qquad l<N/2.
\end{equation}
For a rotationally invariant ground state $\Drec^{\cF}(l)|0\rangle=0$ even at finite $N$. Using the same floor on both sides of the cut preserves the cancellation of the two modular energies for each Schmidt pair.

We take $l=\lfloor(N-1)/2\rfloor$, the most balanced cut with a nonzero coefficient of $D$. Then $\cos\theta_l$ equals $2/N$ at even $N$ and $1/N$ at odd $N$. The denominator in Eq.~\eqref{eq:fullrec} shrinks as $1/N$, amplifying errors in the difference of the two cap matrices.

The larger cap makes the reconstruction sensitive to the floor $p_{\min}$. The rank of $\rho_{N-l}$ cannot exceed the Fock-space dimension of the smaller cap. On the resulting large kernel, $K_{N-l}$ acts as $-\log p_{\min}$. An excited state with weight in this kernel can therefore have a floor-dependent gap even though the vacuum is a zero mode \cite[Appendix~E]{Camasca:2026pmb}. We quantify this dependence in Appendix~\ref{app:fullmod}.

Let us now turn to the three-cap construction. We can avoid the large kernel forced by the unequal dimensions of the two Hilbert spaces by using only caps containing at most half the orbitals. We then have to cancel the edge terms by combining caps of different sizes. The number of caps we need depends on which terms we wish to cancel.

We measure lengths in units of $R$, so a circular edge has geodesic curvature $\kappa=\cot\theta$. Following Refs.~\cite{Camasca:2026awd,Camasca:2026pmb}, we model the UV contribution by a local curvature expansion,
\begin{equation}\label{eq:edge-expansion}
K_A^{\rm UV}=\oint_{\partial A}d\ell\,
\sum_{k\ge0}\kappa^k\mathcal E_k^{\hat\nu}.
\end{equation}
The edge operators $\mathcal E_k^{\hat\nu}$ depend on the cap only through its outward normal $\hat\nu$. Their coefficients depend on the UV cutoff $\delta$. Rotation averaging turns the term of order $\kappa^k$ into a cap-independent operator $\bar{\mathcal E}_k$ multiplied by $\oint d\ell\,\kappa^k$, where $d\ell$ is the edge line element. Through quadratic order, this gives
\begin{equation}\label{eq:expansion}
\begin{aligned}
\Kbar(\theta)\simeq{}&\mathcal V(\theta)D+|\partial A|\,\bar{\mathcal E}_0\\
&+\cC(\theta)\,\bar{\mathcal E}_1+\cG(\theta)\,\bar{\mathcal E}_2+\mathrm{const}.
\end{aligned}
\end{equation}
Here $\cC(\theta)$ and $\cG(\theta)$ are the integrals of $\kappa$ and $\kappa^2$ along the edge. Their angular dependence is given in Appendix~\ref{app:impl}. With three cap radii we can fix the coefficient of $D$ and cancel both the edge-length term and one of the two curvature terms. To keep the curvature small we use the three largest caps no bigger than a hemisphere \cite{Camasca:2026awd,Camasca:2026pmb},
\begin{equation}\label{eq:cap-choice}
l=\lfloor N/2\rfloor-2,\quad\lfloor N/2\rfloor-1,\quad\lfloor N/2\rfloor.
\end{equation}
Writing $\mathcal V_l=\mathcal V(\theta_l)$ and similarly for the edge weights, we form $\Drec=\sum_l w_l\Kbar(\theta_l)$ with
\begin{equation}\label{eq:conditions}
\begin{gathered}
\sum_l w_l\mathcal V_l=1,\qquad
\sum_l w_l|\partial A_l|=0,\\
\sum_l w_l\cC_l=0\quad\hbox{or}\quad
\sum_l w_l\cG_l=0.
\end{gathered}
\end{equation}
We denote the two choices by $\cC$ and $\cG$, after the curvature term each removes.

The distinction between the two choices is related to the behavior of the edge operators under complementation. By purity $\widehat K_A$ annihilates the ground state. The continuum charge $\widehat K_A^{\rm CFT}$ also annihilates the vacuum. Thus Eq.~\eqref{eq:ansatz} requires the UV terms of $A$ and $\bar A$ to agree on $|0\rangle$. Exchanging $A$ and $\bar A$ reverses both $\hat\nu$ and $\kappa$. The additional local assumption $\mathcal E_k^{-\hat\nu}\simeq(-1)^k\mathcal E_k^{\hat\nu}$ extends this agreement term by term to low-energy matrix elements \cite{Camasca:2026pmb}. The rotation average pairs opposite normals, so under this assumption the odd powers of $\kappa$ vanish. The first surviving curvature correction is then the one canceled by $\cG$. In $\cF$ the even powers cancel between the cap and its complement independently of this assumption.

The three constructions differ in their sensitivity to the edge operators and to the small eigenvalues of the reduced density matrices. Nevertheless, for our choice of cuts at even $N$, $\cG$ and $\cF$ approximate the same derivative of $\Kbar(\theta)$ with respect to $\cos\theta$ at the hemisphere by one-sided and centered differences, respectively (Appendix~\ref{app:spacing}). If the term linear in curvature is present, it gives the same leading contribution to both reconstructions. We compare the three constructions at fixed trial space and probe.

\subsection{Reconstruction of low-lying states}\label{sec:trial}

Equation~\eqref{eq:ansatz} concerns only low-energy matrix elements. In the full Hilbert space the signed combinations of cap matrices can produce spurious low levels (Appendix~\ref{app:impl}). We therefore restrict all three reconstructions to the same trial space $\cB$ of density excitations of the ground state. Since these excitations can contain high-energy components, we test the effect of enlarging $\cB$ in the Ising models (Appendix~\ref{app:isingmodels}).

For the projected fermion field $c(\Omega)$ and a flavor matrix $M^a$, let $n^a(\Omega)=c^\dagger(\Omega)M^ac(\Omega)$. Projecting $n^a(\Omega)$ onto ordinary orthonormal spherical harmonics gives the density modes $n^a_{jq}$ up to an overall factor common to all modes \cite{Hu:2023xak}. Here $j$ is the angular momentum and $q$ its magnetic quantum number. Rotational invariance allows us to work with the $L_z=0$ components of the trial multiplets. For the 3D examples we take
\begin{equation}\label{eq:basis}
|0\rangle,\qquad n^a_{L0}|0\rangle,\qquad
\sum_q\langle j_1q;j_2,-q|L0\rangle\,n^a_{j_1q}n^b_{j_2,-q}|0\rangle,
\end{equation}
where $a,b$ label flavor channels and the bracket is a Clebsch--Gordan coefficient coupling the two density modes to total angular momentum $L$. For the Ising model the flavor matrices are $M^a=1,\mathsf X,\mathrm i\mathsf Y,\mathsf Z$ for $a=0,x,y,z$, where $\mathsf X,\mathsf Y,\mathsf Z$ are Pauli matrices. We retain $j_1,j_2,L\le2$ and a subset of the two-body flavor channels (Appendix~\ref{app:impl}).

Within each symmetry sector we orthonormalize these states and generate complete spin multiplets. Averaging the matrix elements of each $K_l$ over the $2L+1$ magnetic components implements Eq.~\eqref{eq:rotation-average}. We then diagonalize the appropriate combination of these matrices. We label the sector projections of the trial states in Eq.~\eqref{eq:basis} by $\mu$ and write them as $\mathcal A_\mu|0\rangle$. Each eigenstate then has the form
\begin{equation}\label{eq:state}
|\alpha_{\rm rec}\rangle=\sum_\mu\xi_\mu^\alpha\mathcal A_\mu|0\rangle .
\end{equation}
Appendix~\ref{app:impl} gives the coefficients in terms of the eigenvectors and eigenvalues of the Gram matrix.

The reconstructed vacuum $|0_{\rm rec}\rangle$ is the lowest state with the quantum numbers of $|0\rangle$. In schemes $\cC$ and $\cG$ it can differ from $|0\rangle$. In scheme $\cF$ we check that no level in this sector lies below the vacuum zero mode, allowing for the small vacuum residual in DMRG (Appendix~\ref{sec:control}). We subtract the eigenvalue of $|0_{\rm rec}\rangle$ from every level to remove any additive constant. The gaps estimate scaling dimensions. We identify the excited states by their quantum numbers and level ordering. The separation of primaries and descendants requires additional care (Sec.~\ref{sec:stress}).

\section{Structure constants from reconstructed states}\label{sec:ope}

Consider again the Ising coefficient $f_{\sigma\sigma\epsilon}$. By the state--operator correspondence, the three-point function $\langle\sigma\sigma\epsilon\rangle$ determines both the matrix element of $\sigma$ between $|\sigma\rangle$ and $|\epsilon\rangle$ and that of $\epsilon$ between two $|\sigma\rangle$ states \cite{Cardy:1984rp,Hu:2023xak}. On the fuzzy sphere these two ways of computing the same coefficient involve different density operators.

For either choice of density, substituting Eq.~\eqref{eq:state} for the two external states gives
\begin{equation}\label{eq:ground-state-matrix-element}
\langle\alpha_{\rm rec}|n^a_{j0}|\beta_{\rm rec}\rangle
=\sum_{\mu\mu'}(\xi_\mu^\alpha)^*\xi_{\mu'}^\beta
\langle0|\mathcal A_\mu^\dagger n^a_{j0}\mathcal A_{\mu'}|0\rangle.
\end{equation}
The coefficients $\xi_\mu^\alpha$ follow from diagonalizing $\Drec$ in the trial space. The remaining quantities are ground-state correlators of microscopic operators. The microscopic operator algebra is essential here. For instance, all cap modular Hamiltonians of the $\mathbb Z_2$-symmetric Ising vacuum are even, so no combination of them can supply the odd density $n^z$ that probes $\sigma$.

To relate a matrix element of the density to the corresponding OPE coefficient, we expand the density in CFT operators with the same quantum numbers, including descendants \cite{Hu:2023xak},
\begin{equation}\label{eq:density-expansion}
\frac{n^a(\Omega)}{R^2}=\sum_{\mathcal O}\gamma^a_{\mathcal O}\,R^{-\Delta_{\mathcal O}}\,\mathcal O(\Omega),
\end{equation}
where the operators on the right are evaluated on the unit sphere and $\Delta_{\mathcal O}$ denotes the scaling dimension of $\mathcal O$. The factor $R^{-2}$ converts the density per unit solid angle to a density per unit area.

Consider the leading contribution of $\sigma$ to $n^z$. Placing $\epsilon$ at the origin and one $\sigma$ at infinity in the three-point function gives $\langle\sigma|\sigma(\Omega)|\epsilon\rangle=f_{\sigma\sigma\epsilon}$ on the unit sphere. The normalized two-point function gives $\langle0|\sigma(\Omega)|\sigma\rangle=1$. Both matrix elements are independent of $\Omega$. For the uniform mode $n^z_{00}=\int d\Omega\,n^z(\Omega)$, Eq.~\eqref{eq:density-expansion} then gives, to leading order,
\begin{equation*}
\begin{aligned}
\langle\sigma|n^z_{00}|\epsilon\rangle
&\simeq 4\pi\gamma^z_\sigma R^{2-\Delta_\sigma} f_{\sigma\sigma\epsilon},\\
\langle0|n^z_{00}|\sigma\rangle
&\simeq 4\pi\gamma^z_\sigma R^{2-\Delta_\sigma}.
\end{aligned}
\end{equation*}
Taking the ratio cancels the common factor and leaves $f_{\sigma\sigma\epsilon}$.

The spin-two mode $n^z_{20}$ of the same density connects $|\sigma\rangle$ to the stress-tensor state $|T\rangle$. With normalized states and a reference vacuum $|0_r\rangle$, the two finite-size estimators are \cite{Hu:2023xak}
\begin{equation}\label{eq:ope}
\begin{aligned}
f_{\sigma\sigma\epsilon}(N)&=\frac{\langle\sigma|n^z_{00}|\epsilon\rangle}{\langle0_r|n^z_{00}|\sigma\rangle},\\
f_{\sigma\sigma T}(N)&=\sqrt{\frac{15}{8}}\frac{\langle\sigma|n^z_{20}|T\rangle}{\langle0_r|n^z_{00}|\sigma\rangle}.
\end{aligned}
\end{equation}
The factor $\sqrt{15/8}$ fixes the spin-two normalization in the convention of Ref.~\cite{Hu:2023xak}. To insert $\epsilon$ between the two $\sigma$ states instead, we use the even density $n^x$. Its expansion begins with the identity and $\epsilon$, so we subtract its vacuum expectation value and form
\begin{equation}\label{eq:even-scalar}
f^{(x)}_{\sigma\sigma\epsilon}(N)=
\frac{\langle\sigma|n^x_{00}|\sigma\rangle-\langle0_r|n^x_{00}|0_r\rangle}
{\langle0_r|n^x_{00}|\epsilon\rangle}.
\end{equation}
If the reconstructed states approach the corresponding CFT states and the indicated primaries dominate the two densities after vacuum subtraction, both ratios approach $f_{\sigma\sigma\epsilon}$. At finite $R$ they receive different corrections from the other operators in Eq.~\eqref{eq:density-expansion}. For example, the scalar mode of $T_{00}$ in $n^x$ is proportional to $D$. Its diagonal contribution relative to that of $\epsilon$ decays only as $R^{\Delta_\epsilon-3}$ \cite[Eq.~(4.12)]{Fardelli:2026zas}.

We evaluate these ratios using the eigenstates of $\Drec$, with $|0_r\rangle=|0_{\rm rec}\rangle$.\footnote{For the \emph{Hamiltonian estimate} we keep $N$ and the density fixed and evaluate the ratio using eigenstates $|\alpha_H\rangle$ of the microscopic Hamiltonian $H$ and the input vacuum $|0_r\rangle=|0\rangle$. We report magnitudes and, where available, the fidelities $F_\alpha=|\langle\alpha_H|\alpha_{\rm rec}\rangle|^2$.}

\section{Scalar and current matrix elements}\label{sec:3d}

\begin{figure}[!htbp]
\centering\includegraphics[width=\columnwidth]{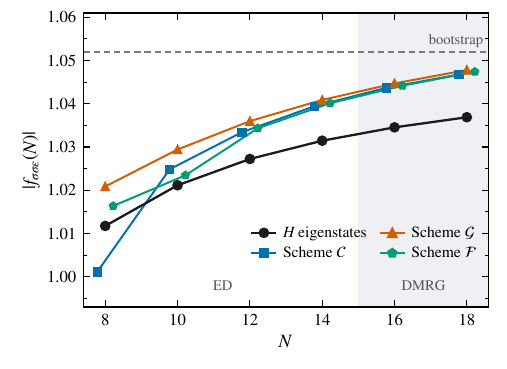}
\caption{Estimates of $|f_{\sigma\sigma\epsilon}|$ from the odd density $n^z$ in Ising model A. We use exact diagonalization (ED) in the unshaded region and the density-matrix renormalization group (DMRG) in the shaded region. The dashed line gives the bootstrap value \cite{Kos:2016ysd}. We offset $\cC$ and $\cF$ horizontally for clarity. Lines connecting points guide the eye.}
\label{fig:ope}
\end{figure}

We begin with the ground state of the Ising model of Ref.~\cite{Zhu:2022gjc} (model A). In each of the three reconstructions of $D$, we identify the lowest $\mathbb Z_2$-odd scalar with $\sigma$ and the lowest nontrivial $\mathbb Z_2$-even scalar with $\epsilon$. We use the uniform mode of the odd density $n^z$ to evaluate the first ratio in Eq.~\eqref{eq:ope}. Figure~\ref{fig:ope} shows how the three estimates of $|f_{\sigma\sigma\epsilon}|$ approach the bootstrap value from below as $N$ increases.

Keeping $n^z$ fixed, we repeat the reconstruction for the ground states of three other Ising models, B, V2 and MV (Appendix~\ref{app:isingmodels}). At the largest size studied, all three schemes give estimates close to the bootstrap value in models A and MV and considerably above it in B and V2 (Table~\ref{tab:compare}).

\begin{table}[!htbp]
\centering\small\setlength{\tabcolsep}{3pt}
\begin{tabular}{@{}llrrrrr@{}}
\toprule
Model & Probe & $H$ & $\cC$ & $\cG$ & $\cF$ & CFT \\
\midrule
A & $n^{z}$ & 1.037 & 1.047 & 1.048 & 1.047 & 1.052 \\
B & $n^{z}$ & 1.201 & 1.192 & 1.210 & 1.209 & 1.052 \\
V2 & $n^{z}$ & 1.156 & 1.150 & 1.166 & 1.166 & 1.052 \\
MV & $n^{z}$ & 1.047 & 1.055 & 1.058 & 1.058 & 1.052 \\
\midrule
A & $n^{x}$ & 1.327 & 1.362 & 1.344 & 1.344 & 1.052 \\
\midrule
$O(3)$ & $n^{\phi}$ & 0.965 & 0.970 & 0.969 & 0.969 & 1.010 \\
$O(3)$ & $n^{t}$ & 1.358 & 1.357 & 1.354 & 1.356 & 1.010 \\
\midrule
$O(2)$ & $n^{+}$ & 0.754 & 0.755 & 0.751 & 0.752 & 0.744 \\
\bottomrule
\end{tabular}
\caption{Magnitudes at the largest sizes studied. The Ising rows give $f_{\sigma\sigma\epsilon}$ at $N=18$ (Appendix~\ref{app:isingmodels}), the $O(3)$ rows $f_{\phi\phi t}$ at $N=10$ [Eq.~\eqref{eq:opeo3} and Appendix~\ref{app:o3}] and the $O(2)$ row $f_{\phi\bar\phi J}$ at $N=12$ [Eq.~\eqref{eq:current} and Appendix~\ref{app:o2}]. These appendices also specify the couplings and numerical parameters. Each row uses the same probe for $H$ and the three reconstructions. The last column gives the continuum benchmarks \cite{Kos:2016ysd,Chester:2019ifh,Chester:2020iyt}. Models B and V2 are tuned at $N=12$, and their scalar levels drift away from the CFT values at larger $N$ (Appendix~\ref{app:isingmodels}).}
\label{tab:compare}
\end{table}

In model A we can use the same reconstructed states to estimate $|f_{\sigma\sigma\epsilon}|$ with the even density $n^x$ [Eq.~\eqref{eq:even-scalar}]. The two estimates approach the bootstrap value from opposite sides as $N$ increases, although the estimate from $n^x$ remains well above it even at the largest size studied.

The dependence on the choice of density is particularly pronounced for $f_{\phi\phi t}$ in the $O(3)$ Wilson--Fisher CFT. Here $\phi$ is the order parameter and $t$ is the symmetric traceless tensor of $O(3)$. Both have spin zero. We choose the third component $\phi_3$ and the component $t_0$ along $\mathrm{diag}(-1,-1,2)/\sqrt6$.

In the four-flavor model of Ref.~\cite{Guo:2025odn}, the flavor components of $c(\Omega)$ form a singlet $c^0$ and a vector $(c^1,c^2,c^3)$. We build the vector density $n^\phi$ from $(c^0)^\dagger c^3+\mathrm{h.c.}$ and the tensor density $n^t$ from $2(c^3)^\dagger c^3-(c^1)^\dagger c^1-(c^2)^\dagger c^2$. The two ratios are
\begin{equation}\label{eq:opeo3}
\begin{aligned}
f_{\phi\phi t}^{(\phi)}(N)&=\frac{\langle\phi_3|n^\phi_{00}|t_0\rangle}
{\langle0_r|n^\phi_{00}|\phi_3\rangle},\\
f_{\phi\phi t}^{(t)}(N)&=\frac{\langle\phi_3|n^t_{00}|\phi_3\rangle}
{\langle0_r|n^t_{00}|t_0\rangle}.
\end{aligned}
\end{equation}
Here $\langle0_r|n^t_{00}|0_r\rangle$ vanishes by $O(3)$ symmetry. The two ratios estimate the same CFT coefficient. At $N=8,9,10$, the vector density gives an estimate below the bootstrap value and the tensor density gives one well above it. As in the Ising model, the two estimates draw closer as $N$ increases (Appendix~\ref{app:o3}).

In both examples, changing the density has a much larger effect on the estimate than replacing the reconstructed states by Hamiltonian eigenstates at the same size (Table~\ref{tab:compare}). In all four Ising models at $N=18$, diagonalizing $\Drec$ brings the odd-density estimate closer to the Hamiltonian value than either individual trial-state estimate. All three schemes agree with this value to about one percent (Table~\ref{tab:direct}).

In the $O(2)$ Wilson--Fisher CFT we can use two angular momentum modes of a single density to extract the couplings of the order parameter $\phi$ to the singlet scalar $s$ and the conserved current $J$. In the three-flavor model of Ref.~\cite{Guo:2025odn}, the flavor components $c^0,c^+,c^-$ of $c(\Omega)$ carry charges $0,+1,-1$, respectively. The leading operator in the charge-one density $n^+$, built from $(c^+)^\dagger c^0+(c^0)^\dagger c^-$, is $\phi$. Its uniform mode connects $|\phi\rangle$ to $|s\rangle$, while its spin-one mode connects $|\phi\rangle$ to $|J\rangle$. For the current we obtain
\begin{equation}\label{eq:current}
f_{\phi\bar\phi J}(N)=\sqrt3\,\frac{\langle\phi|n^+_{10}|J\rangle}{\langle\phi|n^+_{00}|0_r\rangle},
\end{equation}
where $\sqrt3$ normalizes the spin-one structure to unit norm. In all three reconstructions the current coefficient varies little with size and lies close to its bootstrap value. The estimates of the singlet coefficient $|f_{\phi\bar\phi s}|$ remain appreciably below its bootstrap value (Table~\ref{tab:o2}).

\section{Stress tensor and descendant mixing}\label{sec:stress}

In Ising model A we used the uniform mode of $n^z$ to estimate $f_{\sigma\sigma\epsilon}$. We can use the spin-two mode of the same density to estimate $f_{\sigma\sigma T}$. The two ratios in Eq.~\eqref{eq:ope} share the state $|\sigma_{\rm rec}\rangle$ and the vacuum-to-$\sigma$ matrix element in the denominator. It remains to identify the stress-tensor state.

\begin{figure}[!htbp]
\centering\includegraphics[width=\columnwidth]{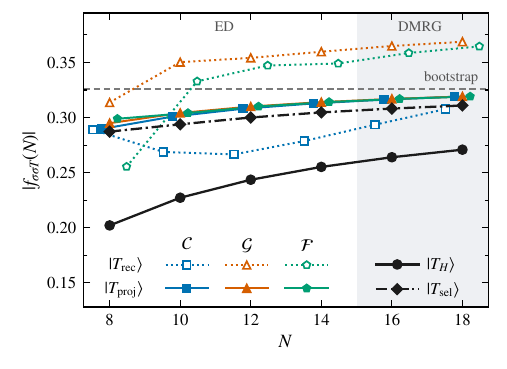}
\caption{Estimates of $|f_{\sigma\sigma T}|$ from the odd density $n^z$ in Ising model A. For $\cC$ (squares), $\cG$ (triangles) and $\cF$ (pentagons), open symbols on dotted lines denote $|T_{\rm rec}\rangle$ before projection and filled symbols on solid lines denote $|T_{\rm proj}\rangle$ after projection. Black circles denote the lowest even spin-two eigenstate $|T_H\rangle$ of $H$ and black diamonds the combination $|T_{\rm sel}\rangle$ selected by Eq.~\eqref{eq:projected-primary}. The gray dashed line gives the bootstrap value \cite{Simmons-Duffin:2016wlq,Hu:2023xak}. We offset the symbols horizontally for clarity.}
\label{fig:T}
\end{figure}

We first take $|T_{\rm rec}\rangle$ to be the lowest $\mathbb Z_2$-even spin-two eigenstate of $\Drec$ and evaluate $\langle\sigma_{\rm rec}|n^z_{20}|T_{\rm rec}\rangle$. The three reconstructions now give quite different estimates of $|f_{\sigma\sigma T}|$ (open symbols in Fig.~\ref{fig:T}), even though they agree closely for $|f_{\sigma\sigma\epsilon}|$ (Fig.~\ref{fig:ope}).

In the Ising CFT the stress tensor $T$ and the traceless spin-two descendant $\partial^2\epsilon$ have the same quantum numbers and nearby dimensions, $3$ and $\Delta_\epsilon+2\simeq3.41$, respectively \cite{Kos:2016ysd}. The two states can therefore mix at finite size \cite{Fardelli:2026zas}. The small gap enhances the effect of an off-diagonal perturbation since the first-order admixture is inversely proportional to this gap [Eq.~\eqref{eq:mixing}].

As a primary, $T$ is orthogonal to descendants. In radial quantization $\mathcal P_z^\dagger=\mathcal K_z$, so $\mathcal K_z|T\rangle=0$ implies $\langle T|\mathcal P_z^2|\epsilon\rangle=0$. We can therefore separate the two states by constructing the spin-two part of $\mathcal P_z^2|\epsilon\rangle$ and projecting it out. For this purpose it suffices to act on the first descendant $|\partial\epsilon\rangle\propto\mathcal P_z|\epsilon\rangle$ with $\Lambda_z=\mathcal P_z+\mathcal K_z$. The lowering term $\mathcal K_z\mathcal P_z|\epsilon\rangle$ is a scalar and drops out upon projection onto spin two.

On the fuzzy sphere the modular Hamiltonian of a hemisphere supplies an approximation to $\Lambda_z$. At even $N$ we take $\mathcal B_z=K_{N/2}^{(1)}$, the $L_z=0$ component of its rank-one part. Its continuum contribution is $\pi\Lambda_z/2$ by Eq.~\eqref{eq:hemisphere-vector}. At the hemisphere $\kappa=0$ and the cap center is $-\hat\nu$ at every point of the edge. The vector average of the remaining edge term therefore vanishes if $\mathcal E_0^{\hat\nu}$ is even under reversal of the normal, as assumed in Sec.~\ref{sec:fullmod} \cite{Camasca:2026pmb}.

In each reconstruction we identify $|\partial\epsilon_{\rm rec}\rangle$ with the $L_z=0$ component of the lowest $\mathbb Z_2$-even spin-one multiplet of $\Drec$. Our approximation to $|\partial^2\epsilon\rangle$ is the normalized state
\begin{equation}\label{eq:desc}
 |\zeta_{\rm rec}\rangle\ \propto\ 
 \Pi_{L=2}\mathcal B_z|\partial\epsilon_{\rm rec}\rangle ,
\end{equation}
where $\Pi_{L=2}$ projects onto spin two within the trial space. We restrict the even spin-two sector to states orthogonal to $|\zeta_{\rm rec}\rangle$ and rediagonalize $\Drec$ in this subspace. We denote the lowest state by $|T_{\rm proj}\rangle$ (Appendix~\ref{app:descendant}).

Replacing $|T_{\rm rec}\rangle$ by $|T_{\rm proj}\rangle$ in Eq.~\eqref{eq:ope} brings the three estimates of $|f_{\sigma\sigma T}|$ into close agreement at every size studied. The filled squares, triangles and pentagons in Fig.~\ref{fig:T} trace nearly a single curve approaching the bootstrap value from below.\footnote{For comparison, we select a combination $|T_{\rm sel}\rangle$ of $|T_H\rangle$ and $|\partial^2\epsilon_H\rangle$ by imposing one component of the primary condition (Appendix~\ref{app:mixing}). The lowering operator uses the energies of $H$ and the same $\mathcal B_z$ as the projection. Varying $\mathcal B_z$ can shift both estimates together (Table~\ref{tab:generators}). Related constructions use the microscopic energy density \cite{Fardelli:2024qla,Fardelli:2026zas}.} At $N=14$ we find similar agreement among the three schemes in each of the other Ising models (Table~\ref{tab:isingmodels}).

Keeping $|T_{\rm proj}\rangle$ fixed in each scheme, we can also compute $|f_{\epsilon\epsilon T}|$ using the spin-two mode of the even density $n^x$ [Eq.~\eqref{eq:even}]. The three estimates show a larger spread and remain well above the bootstrap value (Fig.~\ref{fig:even}).

We find a similar pattern in the $O(2)$ and $O(3)$ models, where we project out an approximation to $\partial^2s$ with the singlet scalar $s$ in place of $\epsilon$. At the sizes accessible to ED the three schemes agree closely for the coupling of $T$ to the order parameter, while the estimates of $|f_{ssT}|$ vary more across schemes (Appendices~\ref{app:o2} and \ref{app:o3}).

In Ising model A all three reconstructions use the same hemisphere operator $\mathcal B_z$ to identify the descendant. The stress-tensor Ward identity provides a consistency check on the two OPE coefficients and the scalar gaps reconstructed from the same ground state. In the Ising CFT it gives \cite{Simmons-Duffin:2016wlq}
\begin{equation}\label{eq:ward-check}
\frac{f_{\sigma\sigma T}}{f_{\epsilon\epsilon T}}
=\frac{\Delta_\sigma}{\Delta_\epsilon}.
\end{equation}
On the left we take the ratio of the OPE magnitudes obtained with the same spin-two state. On the right we take the ratio of the $\sigma$ and $\epsilon$ gaps of $\Drec$.

The OPE ratio increases with $N$ while the gap ratio changes little (Table~\ref{tab:ward}). For $N\geq10$ projection brings the two ratios closer in $\cC$ and moves them farther apart in $\cG$ and $\cF$. At the largest size the OPE ratio after projection lies about $30\%$ below the gap ratio in all three reconstructions. We find a comparable deficit in the Hamiltonian calculation with $|T_{\rm sel}\rangle$. Most of the deficit comes from the large value of $|f_{\epsilon\epsilon T}|$.

\section{Discussion and outlook}\label{sec:disc}

In radial quantization the operator dimensions of a CFT are the eigenvalues of the dilatation operator, while the structure constants can be obtained from matrix elements of local operators between its eigenstates. Given a critical ground state, the entanglement bootstrap reconstructs the dilatation operator from the modular Hamiltonians of spherical caps \cite{Camasca:2026awd,Camasca:2026pmb}. On the fuzzy sphere we have used the eigenvectors of $\Drec$ to compute the matrix elements of microscopic densities and hence to estimate the structure constants.\footnote{The question of which properties of a field theory can be recovered from a single ground state also arises in gapped systems. Del Zotto, Gadde and Putrov~\cite{DelZotto:2026fpw,DelZotto:2026dkg} have proposed a relation between multipartite entanglement invariants of the ground state and partition functions of the low-energy topological quantum field theory. It would be interesting to incorporate some of their ideas into the entanglement bootstrap program.}

At finite size we can estimate the same OPE coefficient using different microscopic densities. For $|f_{\sigma\sigma\epsilon}|$ in Ising model A and $|f_{\phi\phi t}|$ in the $O(3)$ model, the two estimates approach the respective bootstrap values from opposite sides as the system size increases. In the $O(2)$ model we can also use different angular momentum modes of a single density to obtain the scalar and current coefficients. The current coefficient lies close to its bootstrap value even at the smallest sizes studied.

The stress tensor illustrates the importance of distinguishing primaries from descendants when extracting OPE coefficients. In the Ising model we can construct an approximation to $\partial^2\epsilon$ from the ground state itself. Projecting it out brings the three estimates of $|f_{\sigma\sigma T}|$ into close agreement. In model A, however, the estimate of $|f_{\epsilon\epsilon T}|$ obtained with the same projected stress-tensor state remains well above its bootstrap value, accounting for most of the observed deviation from the Ward identity.

To establish convergence to the CFT values we still need to understand how the choice of trial space and the treatment of small Schmidt weights affect the matrix elements as the system size increases.

We can apply the entanglement bootstrap to trial wavefunctions even when their parent Hamiltonians are unknown. For instance, Ref.~\cite{Camasca:2026awd} obtained the spectrum from the trial wavefunctions of Ref.~\cite{He:2025ong}. A local parent Hamiltonian inferred from a wavefunction has an undetermined overall scale \cite{Qi:2019brg,Chertkov:2018fbt}. The cap geometry fixes the normalization of $\Drec$, so its gaps estimate scaling dimensions without further calibration. We can now extract OPE coefficients from the same wavefunctions using ratios of matrix elements that are independent of this overall scale. We plan to use this approach to search for new CFTs.

One question that fascinates us is whether we can classify families of CFTs based on the entanglement content of their ground states alone. In two dimensions, for example, the minimal models have an ADE classification \cite{Cappelli:1986hf,Cappelli:1987xt}, and it would be interesting to arrive at a similar classification based on entanglement properties alone. If indeed this is possible in the future, then we can start asking about an entanglement-based distance between different theories.

In this work, we have used the fuzzy sphere regularization to implement the recipe for extracting CFT data. However, the ansatz of Eq.~\eqref{eq:ansatz} is agnostic about the regularization. The question then becomes whether we can find a different regularization in which this ansatz continues to hold. It will be interesting to ask this question in an analytic version of the entanglement bootstrap, which may give us a handle on holographic CFTs.

\begin{acknowledgments}
\emph{Acknowledgments.}\enspace
We thank Kimyeong Lee, John McGreevy and Bowen Shi for useful discussions and Ning Bao for comments on the draft. We also thank Bartek Czech, Liam Fitzpatrick, Ling Yan Hung, Vishnu Jejjala and David Simmons-Duffin for conversations surrounding the use of entanglement for bootstrapping CFT data over the past few years. This work is supported by the Beijing Institute of Mathematical Sciences and Applications. Part of the computations used TeNPy \cite{Hauschild:2018kmz}.

\medskip
\emph{AI disclosure}: Claude Opus 5.5 was used to write and debug numerical scripts. The appendices were written using Claude Opus 5.5. Various presentation changes in the final draft were made using Astra 6.3. The author is solely responsible for the results and conclusions.
\end{acknowledgments}

\appendix
\setcounter{secnumdepth}{3}
\renewcommand{\arraystretch}{1.08}

\section{Numerical construction and convergence}\label{app:impl}
\subsection{Orbitals, density modes and cap weights}

In a standard gauge, the orbital wavefunctions are \cite{Fardelli:2024qla}
\begin{equation}\label{eq:orbital}
Y_m(\theta',\varphi)\propto e^{\mathrm im\varphi}
\cos^{(N-1)/2+m}\tfrac{\theta'}2\,\sin^{(N-1)/2-m}\tfrac{\theta'}2,
\end{equation}
where $m=-(N-1)/2,\ldots,(N-1)/2$ and $(\theta',\varphi)$ are the polar and azimuthal angles. We normalize the orbitals by $\int d\Omega\,|Y_m|^2=1$. The field $c(\Omega)=\sum_mY_m(\Omega)c_m$ collects all flavors, with $c_m$ the column of annihilation operators in orbital $m$. Projection to the lowest Landau level smears $n^a(\Omega)=c^\dagger(\Omega)M^ac(\Omega)$ over the magnetic length $\ell_B$, so locality is recovered at larger scales.

For orthonormal spherical harmonics $Y^{\rm sph}_{jq}\propto e^{\mathrm iq\varphi}$, our convention for the density modes is
\begin{equation}
n^a_{jq}=\sqrt{4\pi}\sum_{m,m'} c^\dagger_m M^a c_{m'}
\int d\Omega\,Y_m^*Y^{\rm sph}_{jq}Y_{m'} .
\end{equation}
The azimuthal integral fixes $m-m'=q$. With the factor $\sqrt{4\pi}$, the uniform mode $n^0_{00}$ counts the particles. This common normalization cancels in the OPE ratios.

On the unit two-sphere the integral in Eq.~\eqref{eq:bulk-weight} reduces to $2\pi\int_{\cos\theta}^1 (u-\cos\theta)\,du$, where $u=\cos\theta'$. Combining this integral with those of $1$, $\kappa$ and $\kappa^2$ along the edge gives the four weights in Eq.~\eqref{eq:expansion},
\begin{equation}\label{eq:cap-geometry}
\begin{gathered}
\mathcal V(\theta)=\frac{\pi}{2}\frac{(1-\cos\theta)^2}{\sin\theta},\qquad
|\partial A|=2\pi\sin\theta,\\
\cC(\theta)=2\pi\cos\theta,\qquad
\cG(\theta)=2\pi\frac{\cos^2\theta}{\sin\theta}.
\end{gathered}
\end{equation}

\subsection{Trial space and rotation average}

The signed combinations of cap matrices can produce spurious low levels (Sec.~\ref{sec:trial}). In Ising model A at $N=8$ and $p_{\min}=10^{-14}$, diagonalizing $\Drec^{\cC}$ in the full $L_z=0$ sector gives $25$ levels below the state of largest vacuum overlap. Scheme $\cG$ gives none in the same test. We restrict all three schemes to the same trial space.

In the Ising models we include all four flavor channels in the one-density states of Eq.~\eqref{eq:basis} and restrict the two-density states to $a,b\in\{x,z\}$. We order the pairs $(j,a)$ by increasing $j$, breaking ties in the order $0,x,z,y$, and take $(j_1,a)\leq(j_2,b)$. We include $n^0_{00}$ only in the one-density list since it is constant at fixed particle number. Allowing all four channels in the products at $N=10,12$ changes the estimators by less than $0.5\%$, except for $f_{\epsilon\epsilon\epsilon}$ in Eq.~\eqref{eq:even}, which changes by up to $2\%$.

In Ising ED we discard trial vectors of norm below $10^{-12}$ and project the rest onto sectors of fixed $L$, $\mathbb Z_2$ charge and parity relative to the vacuum. We keep projections with norm above $10^{-8}$ times the original norm. After normalizing each retained projection $\mathcal A_\mu|0\rangle$, we form the Gram matrix $G_{\mu\mu'}=\langle0|\mathcal A_\mu^\dagger\mathcal A_{\mu'}|0\rangle$ in each sector. For orthonormal eigenvectors $W_k$ with eigenvalues $\Gamma_k>10^{-10}\max_{k'}\Gamma_{k'}$, the orthonormal basis and the coefficients in Eq.~\eqref{eq:state} are
\begin{equation}
 |k\rangle=\sum_\mu\frac{(W_k)_\mu}{\sqrt{\Gamma_k}}\mathcal A_\mu|0\rangle,
 \qquad
 \xi_\mu^\alpha=\sum_k\frac{(W_k)_\mu\tilde\xi_k^\alpha}{\sqrt{\Gamma_k}},
\end{equation}
where $\tilde\xi^\alpha$ is the eigenvector of $\Drec$ in this basis.

From each basis state $|k,L,0\rangle$ we generate the components with $L_z>0$ by angular momentum raising. For $L_z<0$ we use the particle--hole parity of Appendix~\ref{app:isingmodels}, which reverses $L_z$ and preserves each cap. In models without this parity we use angular momentum lowering. For two spin-$L$ multiplets Eq.~\eqref{eq:rotation-average} gives
\begin{equation}
 \Kbar^{(L)}_{k k'}(\theta_l)=\frac{1}{2L+1}\sum_{M=-L}^L
 \langle k,L,M|K_l|k',L,M\rangle .
\end{equation}
Unless otherwise specified, we impose the floor $p_{\min}=10^{-14}$ on the eigenvalues of $\rho_l$. This assigns the modular energy $-\log p_{\min}$ to its kernel.

In Ising DMRG we apply the $45$ trial operators identified in ED at $N=8$ to the ground state at each size. We use their ED symmetry labels and apply the same relative Gram threshold to the unnormalized vectors. In model A this leaves $44$ states at $L_z=0$ for both $N=16$ and $18$, the same number as in ED at $N=12$.

For the $O(2)$ and Potts models the Gram ranks obtained with the ED thresholds above are independent of size. Each triple gives the ranks for $L=0,1,2$ at fixed charge. The signs at zero charge denote charge-conjugation parity.
\[
\setlength{\arraycolsep}{3pt}
\begin{array}{c|cccc}
\text{Charge} & 0^+ & 0^- & 1 & 2\\
\hline
O(2) & (11,7,14) & (0,9,5) & (8,14,14) & (7,9,11)\\
\text{Potts} & (8,5,10) & (1,5,3) & (9,11,13) & (9,11,13)
\end{array}
\]
In DMRG for these two models we discard vectors of norm below $10^{-6}$ and parity projections of relative norm below $10^{-3}$ before normalization. Since truncation can lift null directions, we keep the largest Gram eigenvalues in each block up to its ED rank.

\subsection{DMRG implementation and the density-matrix tail}\label{sec:control}

We use two-site DMRG \cite{White:1992zz,Schollwoeck:2010uqf} in TeNPy \cite{Hauschild:2018kmz} for the Ising ground state. We order the fermion modes by orbital, one mode per site, in the flavor basis that diagonalizes $\mathsf X$. Particle number, $L_z$ and $\mathbb Z_2$ charge are conserved. The cap $A_l$ occupies one end of the chain. In terms of its retained Schmidt vectors $|k;A_l\rangle$ and weights $p_k$ we have
\begin{equation}\label{eq:Kmps}
\begin{split}
K_l={}&\sum_k(-\log p_k)|k;A_l\rangle\langle k;A_l|\\
&+(-\log p_{\min})\Big(1-\sum_k|k;A_l\rangle\langle k;A_l|\Big),
\end{split}
\end{equation}
where we raise any retained weight below $p_{\min}$ to $p_{\min}$ as in ED. We represent the densities and angular momentum ladder operators as matrix product operators. After applying them to the ground state we compress the trial states to its bond dimension $\chi$. The matrix elements of $K_l$ then reduce to overlaps with the Schmidt vectors.\footnote{For trial states $|\mu\rangle=\mathcal A_\mu|0\rangle$ and $|\mu'\rangle=\mathcal A_{\mu'}|0\rangle$, the matrix element is $\langle\mu|K_l|\mu'\rangle=(-\log p_{\min})\langle\mu|\mu'\rangle+\sum_k(\log p_{\min}-\log p_k)\langle\mu|k;A_l\rangle\langle k;A_l|\mu'\rangle$. Contracting the cap part of $|\mu'\rangle$ with $|k;A_l\rangle$ gives the partial overlap $\langle k;A_l|\mu'\rangle$, a state on the remaining orbitals. The compression discards singular values below $10^{-10}$.}

We compare DMRG with ED in model A for the five unprojected estimates in Eqs.~\eqref{eq:ope}, \eqref{eq:even-scalar} and \eqref{eq:even}. The maximum absolute difference over these estimates and schemes $\cC$ and $\cG$ is $1.9\times10^{-7}$ at $N=10$ ($\chi=600$), $2.6\times10^{-6}$ at $N=12$ ($\chi=1000$) and $1.03\times10^{-3}$ at $N=14$ ($\chi=1600$). In $\cF$ at $N=8$ and $\chi=400$ the five estimators and both projected stress-tensor estimates agree with ED to within $10^{-9}$ in absolute value.

For the Hamiltonian comparison in model A we target $|\sigma_H\rangle$ as the lowest odd state and $|\epsilon_H\rangle$ as the lowest even state orthogonal to $|0\rangle$, both at $L_z=0$. At $N=12,14$ the resulting Hamiltonian estimate of $f_{\sigma\sigma\epsilon}$ agrees with ED to within $10^{-5}$.

At finite bond dimension the DMRG ground state can break rotational invariance slightly. For $\cF$ we therefore check the relative residual $\|\Drec^{\cF}|0\rangle\|/\|\Drec^{\cF}\|$ in the orthonormal trial basis, using the operator norm in the denominator. The vacuum residual is below $2.5\times10^{-8}$ for all four Ising Hamiltonians at $N=16$ and $18$.

The logarithm in $K_l$ amplifies errors in small Schmidt weights. We simulate truncation in ED at $N=12$ by discarding weights below $p_{\rm th}$. Assigning the discarded directions the modular energy $-\log p_{\rm th}$ amounts to raising the floor from $p_{\min}=10^{-14}$ to $p_{\rm th}$. With $\Delta_T=3$ in each calculation we compare the dimensions of $\sigma,\epsilon,\partial\sigma,\partial\epsilon,\partial^2\sigma$ and $T$ with those at the original floor.

In scheme $\cC$ the maximum shift over these levels and all triples of caps up to a hemisphere grows from at most $0.03$ at $p_{\rm th}=10^{-10}$ to about $0.6$ at $p_{\rm th}=10^{-8}$. Assigning the same discarded directions the modular energy $-\log p_{\min}$ as in Eq.~\eqref{eq:Kmps} reduces the shifts to $0.02$ and $0.18$, respectively.

\subsection{Cap spacing and size dependence}\label{app:spacing}

For even $N$ let $u=\cos\theta$ and write $\mathcal M(u)=\sin\theta\,\Kbar(\theta)$, so that $\mathcal M_l=\sin\theta_l\,\Kbar(\theta_l)$ at the orbital cuts. Multiplying the weights in Eq.~\eqref{eq:cap-geometry} by $\sin\theta$ gives $2\pi(1-u^2)$ and $2\pi u^2$ for the two terms canceled by $\cG$, and $\pi(1-u)^2/2$ for $D$. For the standard cuts, Eqs.~\eqref{eq:fullrec} and \eqref{eq:conditions} then give exactly
\[
\begin{aligned}
\Drec^{\cF}&=\frac{N}{4\pi}\bigl(\mathcal M_{N/2+1}-\mathcal M_{N/2-1}\bigr),\\
\Drec^{\cG}&=\frac{N}{4\pi}\bigl(3\mathcal M_{N/2}-4\mathcal M_{N/2-1}+\mathcal M_{N/2-2}\bigr).
\end{aligned}
\]
Since $\cos\theta_l=1-2l/N$, these are the centered and one-sided approximations to $-\mathcal M'(0)/\pi$ with spacing $2/N$ in $u$. Both are exact for polynomials of degree at most two. As $\sin\theta=\sqrt{1-u^2}=1+O(u^2)$, $\mathcal M$ and $\Kbar$ have the same derivative at $u=0$. A term $2\pi u\,\bar{\mathcal E}_1$ in $\Kbar$ contributes $-2\bar{\mathcal E}_1$ to $-\mathcal M'(0)/\pi$. The two schemes thus share the leading contribution of this edge term if it is present. Their difference is $O(N^{-2})$ for matrix elements that admit a smooth interpolation in $u$ with third derivatives bounded uniformly in $N$.

As $N$ increases, the three consecutive caps with $\cos\theta=4/N,2/N,0$ approach the hemisphere. The sum of the absolute weights grows as $N^2$ in $\cC$ and as $N$ in $\cG$. At $N=14$ these sums are about $37$ and $9$, respectively. The same weights that cancel the edge terms can thus amplify small errors in the cap matrices.

In model A at $N=14$ we also test more widely separated caps and a four-cap combination that cancels both curvature terms. The odd-density estimate of $|f_{\sigma\sigma\epsilon}|$ differs by about $0.7$--$0.9\%$ from the Hamiltonian value, much as for the standard cuts.\footnote{We use the triples $l=(4,5,7)$ and $(3,5,7)$ in both schemes, whose absolute weights sum to $4$--$20$, and the four caps $l=4,\dots,7$, which cancel both curvature terms with absolute weights summing to about $260$. The discrepancies range from $0.67\%$ to $0.94\%$.}

\subsection{Dependence on the eigenvalue floor in scheme \texorpdfstring{$\cF$}{F}}\label{app:fullmod}

We evaluate both terms of Eq.~\eqref{eq:fullrec} using the Schmidt decomposition in each block of fixed cap particle number and cap $L_z$. The weights $p_k$ in Eq.~\eqref{eq:Kmps} are the squared singular values of the ground-state coefficient matrix. We assign the modular energy $\tau=-\log p_{\min}$ to the entire kernel without constructing a basis for it. Using the same floor on both sides makes the input vacuum a zero mode.

Let $P_l(\tau)$ project onto the eigenvectors of $\rho_l$ with eigenvalues below $e^{-\tau}$, including zero, and let $\bar P_l(\tau)$ denote its rotation average. Away from a threshold crossing, $\partial_\tau K_l=P_l(\tau)$. For a nondegenerate level in a fixed symmetry sector of the trial space, the Hellmann--Feynman relation then gives
\begin{equation}\label{eq:fullslope}
\frac{d\Delta_\alpha^{\cF}}{d\tau}=
\frac{\langle\bar P_{N-l}(\tau)-\bar P_l(\tau)\rangle_\alpha}
{2\pi\cot\theta_l},
\end{equation}
where the expectation is in the reconstructed state. The vacuum contributes no slope. For $|T_{\rm rec}\rangle$ the rotation-averaged weight in the kernel of the larger cap accounts for only part of the slope, since the floor can also clip positive weights on either side \cite[Appendix~E]{Camasca:2026pmb}.

For $l=N/2-1$ the vacuum is the lowest state in its symmetry sector at all sizes and floors in Table~\ref{tab:fullscan}. We vary the floor in $\Drec^{\cF}$ while keeping $\mathcal B_z$ fixed.

\begin{table}[!htbp]
\centering\small\setlength{\tabcolsep}{3.3pt}
\begin{tabular}{@{}rrrrrrr@{}}
\toprule
 & & & & & \multicolumn{2}{c}{$|f_{\sigma\sigma T}|$}\\
\cmidrule(l){6-7}
$N$ & $p_{\min}$ & $\Delta_T$ & $F_T$ & $|f_{\sigma\sigma\epsilon}|$ & Before & After\\
\midrule
8 & $10^{-10}$ & 3.828 & 0.975 & 1.0198 & 0.2433 & 0.2979 \\
 & $10^{-14}$ & 4.998 & 0.978 & 1.0164 & 0.2554 & 0.2989 \\
 & $10^{-18}$ & 6.156 & 0.975 & 1.0135 & 0.2595 & 0.2991 \\
\addlinespace
10 & $10^{-10}$ & 3.008 & 0.927 & 1.0288 & 0.3284 & 0.3045 \\
 & $10^{-14}$ & 3.234 & 0.918 & 1.0235 & 0.3329 & 0.3041 \\
 & $10^{-18}$ & 3.451 & 0.913 & 1.0188 & 0.3347 & 0.3040 \\
\addlinespace
14 & $10^{-10}$ & 2.903 & 0.918 & 1.0402 & 0.3680 & 0.3143 \\
 & $10^{-14}$ & 2.954 & 0.944 & 1.0401 & 0.3491 & 0.3141 \\
 & $10^{-18}$ & 2.964 & 0.947 & 1.0404 & 0.3462 & 0.3140 \\
\bottomrule
\end{tabular}
\caption{Floor dependence of $\cF$ in model A (ED). The cut is $l=N/2-1$. We give the uncalibrated gap and fidelity with $|T_H\rangle$ before projection. The last two columns use the odd density before and after projection with $\mathcal B_z$ held fixed at $p_{\min}=10^{-14}$. The Hamiltonian estimates of $|f_{\sigma\sigma\epsilon}|$ are $1.0117$, $1.0211$ and $1.0314$ at $N=8$, $10$ and $14$.}
\label{tab:fullscan}
\end{table}

The floor dependence of the eigenvalues and the OPE ratios can differ markedly (Table~\ref{tab:fullscan}). At $N=8$ the large variation in $\Delta_T$ is accompanied by very little change in the fidelity with $|T_H\rangle$. At $N=10$ the scalar offset from $H$ even changes sign as the floor is lowered. At $N=14$ the offset stays near $0.85\%$ and projection reduces the range of $|f_{\sigma\sigma T}|$ from $0.022$ to less than $0.0004$. The sensitivity depends on the cut as well. At $N=12$ changing the floor from $10^{-10}$ to $10^{-18}$ shifts $\Delta_T$ by $0.13$ for the $(5,7)$ cut and $0.68$ for $(4,8)$.

The accompanying numerical data give the size series of OPE estimators, the complete model A floor scan for the standard cut, the state fidelities and the bond-dimension checks of the scheme-$\cC$ dimensions.

\section{State mixing and primary selection}\label{app:mixing}

As discussed in Sec.~\ref{sec:drec}, an off-diagonal perturbation of $D$ can affect OPE coefficients at first order and scaling dimensions at second order. To study state mixing we write $\Drec=D_H+\delta D$ in a common low-energy space, with $D_H=(R/v)(H-E_0)$ and $E_0$ the ground-state energy. In the Ising model we fix $v$ by $\Delta_{T_H}=3$. For a nondegenerate eigenstate $|\alpha_H\rangle$ of $D_H$ with eigenvalue $\Delta_\alpha$, perturbation theory gives
\begin{align}
|\alpha_{\rm rec}\rangle&=|\alpha_H\rangle+\sum_{\beta\ne\alpha}\frac{(\delta D)_{\beta\alpha}}{\Delta_\alpha-\Delta_\beta}|\beta_H\rangle+O(\delta D^2),\label{eq:mixing}\\
\Delta_{\alpha,\rm rec}-\Delta_\alpha&=(\delta D)_{\alpha\alpha}+\sum_{\beta\ne\alpha}\frac{|(\delta D)_{\beta\alpha}|^2}{\Delta_\alpha-\Delta_\beta}+O(\delta D^3),
\end{align}
where the factor $1/(\Delta_\alpha-\Delta_\beta)$ in Eq.~\eqref{eq:mixing} enhances the admixture of a nearby state with the same quantum numbers \cite{Fardelli:2026zas}. When the off-diagonal matrix element becomes comparable to the gap, the expansion ceases to be reliable. We use direct diagonalization for the comparisons below.

\subsection{Ising scalar admixtures}

In $\cF$ the input vacuum is a zero mode by purity and the lowest state in its sector in our ED trial spaces. At fixed density any difference from the Hamiltonian estimate of $|f_{\sigma\sigma\epsilon}|$ then comes from the $\sigma$ and $\epsilon$ states. In $\cC$ and $\cG$ we must also consider the change of vacuum.

Besides Eq.~\eqref{eq:even-scalar}, we use the even density for two more Ising estimators \cite{Hu:2023xak},
\begin{equation}\label{eq:even}
\begin{aligned}
f_{\epsilon\epsilon\epsilon}(N)&=\frac{\langle\epsilon|n^x_{00}|\epsilon\rangle-\langle0_r|n^x_{00}|0_r\rangle}{\langle0_r|n^x_{00}|\epsilon\rangle},\\
f_{\epsilon\epsilon T}(N)&=\sqrt{\frac{15}{8}}\frac{\langle\epsilon|n^x_{20}|T\rangle}{\langle0_r|n^x_{00}|\epsilon\rangle}.
\end{aligned}
\end{equation}
In model A we choose real-state phases such that $\langle0_r|n^z_{00}|\sigma\rangle$, $\langle0_r|n^x_{00}|\epsilon\rangle$ and $\langle0_r|n^x_{20}|T\rangle$ are positive. With this convention the unprojected estimators are negative and we compare their magnitudes.

Expanding the reconstructed scalar states in the Hamiltonian basis, we find contributions from $\Box\sigma_H$ in $\sigma_{\rm rec}$, and $\Box\epsilon_H$ and the second even scalar $\epsilon'_H$ in $\epsilon_{\rm rec}$. Here $\Box=\sum_i\partial_i^2$ gives the scalar level-two descendant. We reserve $\partial^2\epsilon$ for the traceless spin-two descendant.

To test the effect of these admixtures we rediagonalize $\Drec$ subject to orthogonality to selected Hamiltonian states.\footnote{Since these states do not lie in $\cB$, we project each of them onto $\cB$ and take the lowest eigenvector of $\Drec$ in the orthogonal complement of these projections within the symmetry sector. For $\epsilon_{\rm rec}$ the complement also excludes $|0_{\rm rec}\rangle$.} In scheme $\cG$ at $N=14$, removing $\Box\sigma_H$ nearly eliminates the discrepancy in the odd-density estimate of $|f_{\sigma\sigma\epsilon}|$ (Table~\ref{tab:scalar}). Removing $\epsilon'_H$ has the largest effect on $|f_{\epsilon\epsilon\epsilon}|$. Enlarging the trial space with products of three density modes also reduces the odd-density discrepancy without imposing any orthogonality constraints from $H$ (Appendix~\ref{app:isingmodels}).

\begin{table}[!htbp]
\centering\setlength{\tabcolsep}{5pt}
\begin{tabular}{@{}lrrr@{}}
\toprule
States & $\delta f_{\sigma\sigma\epsilon}$ & $\delta f^{(x)}_{\sigma\sigma\epsilon}$ & $\delta f_{\epsilon\epsilon\epsilon}$ \\
\midrule
Reconstructed & +0.91 & +1.46 & +4.78 \\
$\perp\Box\sigma_H$ & +0.01 & -0.10 & +4.78 \\
$\perp\epsilon'_H$ & +0.86 & +0.56 & -0.94 \\
$\perp\{\Box\sigma_H,\epsilon'_H,\Box\epsilon_H\}$ & -0.16 & +0.24 & -0.18 \\
\bottomrule
\end{tabular}

\caption{Percentage differences from the Hamiltonian-state estimators in scheme $\cG$ for Ising model A at $N=14$ (ED). Each constrained row uses the lowest reconstructed states orthogonal to the indicated Hamiltonian state or states.}
\label{tab:scalar}
\end{table}

For model A at $N=14$ the odd-density discrepancy in $\cC$ rises from $0.77\%$ to $0.99\%$ when we replace $|0_{\rm rec}\rangle$ by $|0\rangle$ and use the normalized component of $|\epsilon_{\rm rec}\rangle$ orthogonal to $|0\rangle$. The reconstructed vacuum thus partly compensates the effect of scalar admixtures on this estimate.

\subsection{The descendant direction}\label{app:descendant}

In model A at $N=12$, replacing only $|T_H\rangle$ by $|T_{\rm rec}\rangle$ in Eq.~\eqref{eq:ope} changes $|f_{\sigma\sigma T}|$ from $0.244$ to $0.356$ in scheme $\cG$. Reconstructing the vacuum and $\sigma$ as well gives $0.354$. The spin-two state thus accounts for almost the entire difference.

\begin{figure}[!htbp]
\centering\includegraphics[width=\columnwidth]{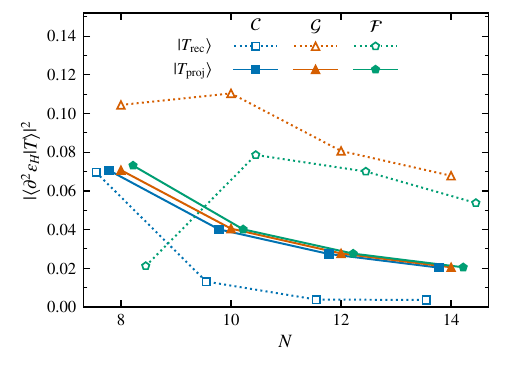}
\caption{Squared overlap of the stress-tensor state with $|\partial^2\epsilon_H\rangle$ in Ising model A (ED). In each scheme open symbols on dotted lines denote $|T_{\rm rec}\rangle$ and filled symbols on solid lines denote $|T_{\rm proj}\rangle$. We offset the symbols horizontally for clarity.}
\label{fig:desc-overlap}
\end{figure}

For the hemisphere operator $\mathcal B_z$ of Sec.~\ref{sec:stress}, Eq.~\eqref{eq:hemisphere-vector} fixes the continuum normalization. At finite even $N$, exchanging the hemispheres reverses the sign of the rank-one component. Since the input state is rotationally invariant and $K_A|0\rangle=K_{\bar A}|0\rangle$ by purity, $\mathcal B_z|0\rangle=0$ exactly. We obtain the matrix elements of $\mathcal B_z$ in $\cB$ from the Wigner--Eckart theorem.\footnote{Since $K_{N/2}$ commutes with $L_z$, its matrix element between equal magnetic components of trial multiplets of spins $L$ and $L'$ is a sum over tensor ranks from $|L-L'|$ to $L+L'$ of reduced matrix elements weighted by Clebsch--Gordan coefficients. For $(L,L')=(0,1)$ only rank one contributes. For $(1,2)$ we solve the equations at the magnetic components $-1,0,1$ for the reduced elements of ranks $1,2,3$ and keep that of rank one. Between equal spins the rank-one part vanishes at $L_z=0$.}

At odd $N$, let $A$ contain the $\lfloor N/2\rfloor$ northernmost orbitals. In the $O(2)$ and $O(3)$ models we use the vector component of the full modular Hamiltonian, $\mathcal B_z\propto\widehat K_A^{(1)}=(K_A-K_{\bar A})^{(1)}$. For the free complex scalar and the Potts model we use $\mathcal B_z=K_A^{(1)}$. Both operators approach multiples of $\Lambda_z$ in the continuum, but only the full modular combination is guaranteed to annihilate a rotationally invariant vacuum at this cut. The overall normalization cancels in Eq.~\eqref{eq:desc}.

In the Ising models we construct $|\zeta_{\rm rec}\rangle$ and rediagonalize $\Drec$ in the $\mathbb Z_2$-even spin-two sector with the particle--hole parity of $|T_{\rm rec}\rangle$. The state we project out differs from the Hamiltonian descendant $|\partial^2\epsilon_H\rangle$. In $\cC$ projection can even increase the squared overlap with $|\partial^2\epsilon_H\rangle$ (Fig.~\ref{fig:desc-overlap}). At $N=14$ all three projected states retain a weight of about $0.02$ on this descendant.

\begin{figure}[!htbp]
\centering\includegraphics[width=\columnwidth]{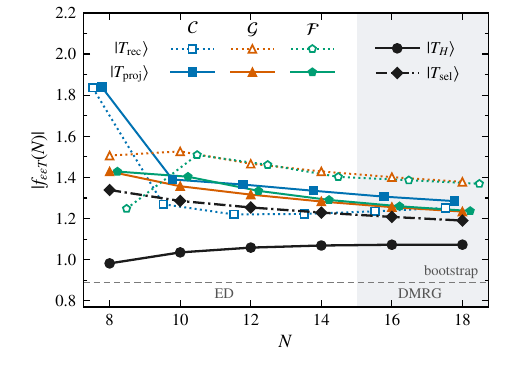}
\caption{Estimates of $|f_{\epsilon\epsilon T}|$ from the even density $n^x$ in Ising model A. Open symbols on dotted lines and filled symbols on solid lines give the estimates before and after projection, respectively. Black circles denote $|T_H\rangle$ and black diamonds $|T_{\rm sel}\rangle$ as in Fig.~\ref{fig:T}. The gray dashed line gives the bootstrap value \cite{Simmons-Duffin:2016wlq,Hu:2023xak}. We offset the symbols horizontally for clarity.}
\label{fig:even}
\end{figure}

At $N=18$ the projected estimates of $|f_{\sigma\sigma T}|$ agree to three decimal places, while those of $|f_{\epsilon\epsilon T}|$ differ by about $0.05$ (Fig.~\ref{fig:even}). Within each scheme we keep the projected stress tensor fixed and change both the external scalar and the density.

\subsection{A one-component primary condition}

Mixing between $T$ and $\partial^2\epsilon$ can also affect the two lowest even spin-two eigenstates of $H$. We use a primary condition to select a combination for comparison with $|T_{\rm proj}\rangle$.

Since $[D,\Lambda_i]=\mathcal P_i-\mathcal K_i$, the exact lowering operator is $\mathcal K_i=(\Lambda_i-[D,\Lambda_i])/2$. A primary obeys $\mathcal K_i|\mathcal O\rangle=0$ for every $i$ \cite{Fardelli:2024qla,Camasca:2026pmb}. To test a Hamiltonian state at finite size we replace $D$ by $D_H$ and $\Lambda_z$ by $\mathcal B_z$ up to an overall factor \cite{Fardelli:2026zas}. This gives
\begin{equation}\label{eq:Kpart}
\begin{gathered}
\mathcal K_z^{\rm app}=\tfrac12\big(\mathcal B_z-[D_H,\mathcal B_z]\big),\\
(\mathcal K_z^{\rm app})_{\alpha\beta}=\tfrac12(1-\Delta_\alpha+\Delta_\beta)(\mathcal B_z)_{\alpha\beta},
\end{gathered}
\end{equation}
where $\Delta_\alpha$ and $\Delta_\beta$ are the eigenvalues of $D_H$. In the span of $|T_H\rangle$ and $|\partial^2\epsilon_H\rangle$ we choose the normalized state $|T_{\rm sel}\rangle$ satisfying
\begin{equation}\label{eq:projected-primary}
\langle\partial\epsilon_H|\mathcal K_z^{\rm app}|T_{\rm sel}\rangle=0,
\end{equation}
which sets a single matrix element of the lowering operator to zero.

In Ising model B at $N=8$, projection in $\cF$ lowers the fidelity with $|T_H\rangle$ from $0.929$ to $0.795$ while raising the fidelity with $|T_{\rm sel}\rangle$ to $0.993$. We find the same trend at this size in model A and in the $O(2)$ and $O(3)$ models.

At $N=16,18$ we use DMRG with $\chi=1600,2000$, respectively. In addition to $|0\rangle$, $|\sigma_H\rangle$ and $|\epsilon_H\rangle$ (Appendix~\ref{sec:control}), we target the lowest $\mathbb Z_2$-even state at $L_z=1$ for $|\partial\epsilon_H\rangle$ and the two lowest at $L_z=2$ for $|T_H\rangle$ and $|\partial^2\epsilon_H\rangle$. Applying the angular-momentum lowering operator as a matrix product operator gives the components at smaller $L_z$. We obtain $\mathcal B_z$ by the Wigner--Eckart theorem from the hemisphere matrix elements of Eq.~\eqref{eq:Kmps} at $L_z=-1,0,1$. Here we use the full Hamiltonian states, while in ED we use their projections onto $\cB$. At $N=8,12$ the selected estimates agree between the two calculations to within $5\times10^{-5}$ for $|f_{\sigma\sigma T}|$ and $2\times10^{-4}$ for $|f_{\epsilon\epsilon T}|$.

\subsection{Dependence on the generator}

Both the descendant projection and the primary condition use $\mathcal B_z$. To test how this shared choice affects their agreement, we replace the hemisphere operator in Eqs.~\eqref{eq:desc} and \eqref{eq:projected-primary} by a vector operator built from two caps or from the microscopic energy density.

For the cap pair $(1,N/2-1)$ we cancel the $L=1$ component of the edge-length term by imposing $\sum_l w_l\sin\theta_l\cos\theta_l=0$. We fix the normalization using the $L=1$ conformal weight
\begin{equation}
\mathcal V^{(1)}(\theta)=\frac{\pi(1-\cos\theta)^2(2+\cos\theta)}{4\sin\theta}.
\end{equation}

For the energy-density generator we integrate the energy density $\mathcal H$ against $\hat n_z$. Here the pseudopotentials are represented as a contact interaction and its Laplacian, with the weight split symmetrically between the two density positions, and the transverse-field term becomes $-\frac{2h}{N+1}\sum_m m\,c_m^\dagger\mathsf Xc_m$, where $h$ is the transverse field of model A (Appendix~\ref{app:isingmodels}). The tuned generator adds a multiple of $n^x_{10}$, chosen to minimize $\|\mathcal B_z|0\rangle\|$ within $\cB$, and the bare generator omits it. Each construction gives a vector operator, which we also denote by $\mathcal B_z$.

\begin{table}[!htbp]
\centering\setlength{\tabcolsep}{4pt}
\begin{tabular}{@{}lrrrrr@{}}
\toprule
Generator & Residual & $F_\zeta^{\cC}$ & $|f^{H,\mathrm{sel}}|$ & $|f^{\cC,\mathrm{proj}}|$ & $|f^{\cG,\mathrm{proj}}|$ \\
\midrule
Hemisphere & 0 & 0.975 & 0.305 & 0.313 & 0.314 \\
Two caps & 0.011 & 0.979 & 0.299 & 0.306 & 0.307 \\
$\mathcal H$, tuned & 0.010 & 0.974 & 0.301 & 0.308 & 0.309 \\
$\mathcal H$, bare & 0.123 & 0.986 & 0.280 & 0.282 & 0.283 \\
\bottomrule
\end{tabular}

\caption{Generator dependence in Ising model A at $N=14$ (ED). The vacuum residual is $\|\mathcal B_z|0\rangle\|/\|\Pi_{L=1}\mathcal B_z|\epsilon_H\rangle\|$ in the retained space, where $\Pi_{L=1}$ projects onto $L=1$, and $F_\zeta^{\cC}=|\langle\partial^2\epsilon_H|\zeta_{\rm rec}\rangle|^2$ uses scheme $\cC$. The last three columns give $|f_{\sigma\sigma T}|$ from Hamiltonian states with the one-component primary condition and from reconstructed states after the descendant projection.}
\label{tab:generators}
\end{table}

Changing $\mathcal B_z$ shifts the projected and selected values together (Table~\ref{tab:generators}). The tuned energy density and the two caps give results close to those of the hemisphere. The bare energy density gives the closest agreement between selection and projection, yet its vacuum residual is the largest.

\subsection{Stress-tensor Ward identity}\label{app:ward}

Table~\ref{tab:ward} compares the two sides of Eq.~\eqref{eq:ward-check} in Ising model A. At finite $N$ we use the ratios
\[
\begin{aligned}
 r_f&=\frac{|f_{\sigma\sigma T}(N)|}{|f_{\epsilon\epsilon T}(N)|},\\
 r_\Delta&=
 \begin{cases}
 \dfrac{E_\sigma-E_0}{E_\epsilon-E_0} & \text{for } H,\\[6pt]
 \dfrac{\Delta_{\sigma,\rm rec}-\Delta_{0,\rm rec}}{\Delta_{\epsilon,\rm rec}-\Delta_{0,\rm rec}} & \text{for } \Drec .
 \end{cases}
\end{aligned}
\]
Here $E_\alpha$ denotes an energy of $H$ and $\Delta_{\alpha,\rm rec}$ the corresponding eigenvalue of $\Drec$, and $\alpha=0$ labels the vacuum. The overall energy scale cancels in $r_\Delta$.

To evaluate $r_f$ we use the same spin-two state for the odd and even densities of Eqs.~\eqref{eq:ope} and \eqref{eq:even}. We vary only this state, replacing $|T_{\rm rec}\rangle$ by $|T_{\rm proj}\rangle$ in the reconstruction and $|T_H\rangle$ by $|T_{\rm sel}\rangle$ in the Hamiltonian calculation.

\begin{table}[!htbp]
\centering\small\setlength{\tabcolsep}{2.6pt}
\begin{tabular}{@{}llrrrrrr@{}}
\toprule
 & $N$ & 8 & 10 & 12 & 14 & 16 & 18 \\
\midrule
$H$ & $r_f^{\rm before}$ & 0.206 & 0.219 & 0.230 & 0.239 & 0.246 & 0.252 \\
 & $r_f^{\rm after}$ & 0.215 & 0.229 & 0.239 & 0.248 & 0.255 & 0.261 \\
 & $r_\Delta$ & 0.374 & 0.373 & 0.372 & 0.371 & 0.371 & 0.371 \\
\midrule
$\cC$ & $r_f^{\rm before}$ & 0.157 & 0.212 & 0.218 & 0.228 & 0.238 & 0.246 \\
 & $r_f^{\rm after}$ & 0.158 & 0.216 & 0.226 & 0.234 & 0.242 & 0.248 \\
 & $r_\Delta$ & 0.384 & 0.375 & 0.374 & 0.374 & 0.373 & 0.372 \\
\midrule
$\cG$ & $r_f^{\rm before}$ & 0.208 & 0.229 & 0.241 & 0.252 & 0.260 & 0.268 \\
 & $r_f^{\rm after}$ & 0.206 & 0.224 & 0.235 & 0.245 & 0.252 & 0.259 \\
 & $r_\Delta$ & 0.378 & 0.376 & 0.375 & 0.374 & 0.373 & 0.372 \\
\midrule
$\cF$ & $r_f^{\rm before}$ & 0.205 & 0.221 & 0.238 & 0.249 & 0.259 & 0.266 \\
 & $r_f^{\rm after}$ & 0.209 & 0.217 & 0.232 & 0.243 & 0.252 & 0.258 \\
 & $r_\Delta$ & 0.365 & 0.371 & 0.373 & 0.373 & 0.372 & 0.372 \\
\bottomrule
\end{tabular}
\caption{Ward identity in Ising model A. We give the ratio $r_f$ of the $\sigma\sigma T$ and $\epsilon\epsilon T$ OPE magnitudes before and after selection in $H$ or projection in $\cC$, $\cG$ and $\cF$. The ratio $r_\Delta$ of the $\sigma$ and $\epsilon$ gaps is unchanged. We use ED through $N=14$ and DMRG at $N=16,18$.}
\label{tab:ward}
\end{table}

Selection in $H$ and projection in $\cC$ bring $r_f$ closer to $r_\Delta$ at every size. Projection in $\cG$ and $\cF$ increases the deficit, with one exception in $\cF$ at $N=8$. At $N=18$ the remaining deficit of $30$--$33\%$ comes mainly from the large denominator $|f_{\epsilon\epsilon T}|$ (Figs.~\ref{fig:T} and \ref{fig:even}).

\section{Three-dimensional models and additional results}\label{app:examples3d}

We use the cuts of Sec.~\ref{sec:fullmod} and the floor $p_{\min}=10^{-14}$ unless otherwise indicated. The one-density states of Eq.~\eqref{eq:basis} include all flavor bilinears. The choice of channels in the two-density states depends on the model.

\begin{figure}[!htbp]
\centering\includegraphics[width=\columnwidth]{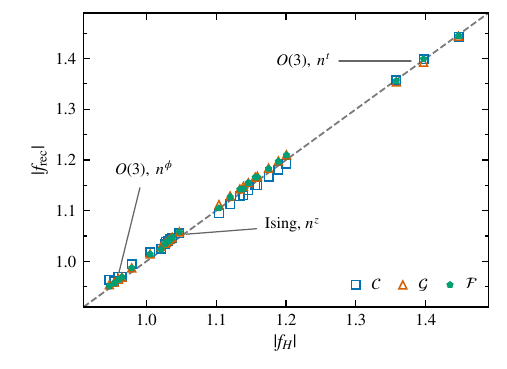}
\caption{Reconstructed and Hamiltonian estimates of $|f_{\sigma\sigma\epsilon}|$ with $n^z$ in the four Ising models at even $N=10$--$18$ and of $|f_{\phi\phi t}|$ with $n^\phi$ and $n^t$ in the $O(3)$ model at $N=8,9,10$. Each point compares the two estimates for a given model, size and density. The dashed diagonal marks equality.}
\label{fig:scalar-comparison}
\end{figure}

Figure~\ref{fig:scalar-comparison} compares the scalar estimates of Sec.~\ref{sec:3d} with those obtained from Hamiltonian eigenstates at the same size. The reconstructed states reproduce both the variation of $|f_{\sigma\sigma\epsilon}|$ across the four Ising models and the separation between the two estimates of $|f_{\phi\phi t}|$ in the $O(3)$ model.

\subsection{Four Ising Hamiltonians}\label{app:isingmodels}

In model A \cite{Zhu:2022gjc} we take $N$ fermions in $N$ orbitals with two flavors per orbital, corresponding to half filling. The density interaction has Haldane pseudopotentials $(V_0,V_1)=(4.75,1)$ and the transverse field is $-h\sum_m c_m^\dagger\mathsf Xc_m$ with $h=3.16$. In the ordered $(\uparrow,\downarrow)$ pair basis the interaction matrix is $2\sum_{\mathcal R}V_{\mathcal R}P_{\mathcal R}$, where $P_{\mathcal R}$ projects onto the channel of relative angular momentum $\mathcal R$. The model preserves rotations, the $\mathbb Z_2$ flavor flip and a parity combining particle--hole conjugation with the flavor flip.

Model B has $(V_0,V_1,h)=(6.5,1,3.8618)$ and model V2 has $(V_0,V_1,V_2,h)=(4.75,1,0.3,3.587)$. All higher pseudopotentials vanish. In these two models we tune $h$ at $N=12$ to minimize the root-mean-square deviation of ten low-lying levels from their CFT dimensions,\footnote{These are $\sigma$, $\epsilon$, $\partial\sigma$, $\partial\epsilon$, $\Box\sigma$, $\partial^2\sigma$, $\partial^2\epsilon$, $\Box\epsilon$, $\epsilon'$ and the lowest $\mathbb Z_2$-odd spin-two primary.} with the spectrum calibrated by $\Delta_T=3$. We hold these fields fixed at other sizes. The scalar levels can then drift away from their CFT values. In model B, for example, $\Delta_\sigma$ in $H$ grows from $0.62$ at $N=10$ to $0.71$ at $N=18$.

For model MV we use a Gaussian form factor of width $1.2$ and couplings $(g_0,g_1)=(3.12263,0.87209)$ in the conventions of Ref.~\cite{Mizohata:2026rbp} (Table~3, original model). We compute all pseudopotentials from Eq.~(2.24) therein with $R^2=N$ and $h=1$, then multiply both the pseudopotentials and $h$ by $3.16$.

We use ED through $N=14$. At $N=16,18$ the ground, trial and Hamiltonian reference states have bond dimension $1600$ and $2000$, respectively, except that the reconstruction in A uses ground and trial states of bond dimension $2400$ at both sizes. For $\cF$ in B, V2 and MV we reuse the density matrix elements of the three-cap calculation, aligning the signs of the orthonormal trial vectors within each symmetry sector. Recomputing $\cC$ and $\cG$ with the shared caps reproduces the original estimators to numerical precision.

To assess the effect of diagonalizing $\Drec$, we also estimate $|f_{\sigma\sigma\epsilon}|$ directly from individual trial states. We keep the trial state for $\sigma$ fixed and vary the operator $\mathcal A$ used to create the trial state for $\epsilon$,
\[
\begin{aligned}
 |\sigma\rangle&\propto n^z_{00}|0\rangle,\\
 |\epsilon\rangle&\propto (\mathcal A-\langle \mathcal A\rangle)|0\rangle,\qquad
 \mathcal A=n^x_{00}\ \text{or}\ (n^z_{00})^2.
\end{aligned}
\]
For either choice of $\mathcal A$ we normalize the states and evaluate Eq.~\eqref{eq:ope} with the input vacuum $|0_r\rangle=|0\rangle$ and the odd probe $n^z_{00}$. For $\mathcal A=(n^z_{00})^2$ the first ratio reduces to
\[
 \sqrt{\frac{\langle(n^z_{00})^4\rangle}{\langle(n^z_{00})^2\rangle^2}-1},
\]
where all expectation values are in $|0\rangle$. In all four models the two choices of $\mathcal A$ give estimates on opposite sides of the Hamiltonian value. Using the eigenstates of $\Drec$ for the vacuum and the two scalars brings the estimate closer to this value in every case (Table~\ref{tab:direct}).

\begin{table}[!htbp]
\centering\small\setlength{\tabcolsep}{5pt}
\begin{tabular}{@{}lrrrrr@{}}
\toprule
 & \multicolumn{2}{c}{Trial states} & \multicolumn{3}{c}{Reconstructed states}\\
\cmidrule(lr){2-3}\cmidrule(l){4-6}
Model & $\mathcal A=n^x_{00}$ & $\mathcal A=(n^z_{00})^2$ & $\cC$ & $\cG$ & $\cF$\\
\midrule
A  & $-9.91$  & $+7.62$ & $+0.95$ & $+1.05$ & $+1.01$\\
B  & $-18.26$ & $+3.45$ & $-0.70$ & $+0.79$ & $+0.74$\\
V2 & $-15.96$ & $+4.55$ & $-0.48$ & $+0.90$ & $+0.85$\\
MV & $-10.30$ & $+7.35$ & $+0.76$ & $+1.03$ & $+0.99$\\
\bottomrule
\end{tabular}
\caption{Percentage differences from the Hamiltonian estimate of $|f_{\sigma\sigma\epsilon}|$ with the odd density at $N=18$ (DMRG). The first two columns use individual trial states and the last three use eigenvectors of $\Drec$ in the space of Eq.~\eqref{eq:basis}.}
\label{tab:direct}
\end{table}

In model A at the standard floor, the difference between the reconstructed and Hamiltonian estimates with $n^z$ grows in all three schemes over the even sizes $N=10$--$18$ (Fig.~\ref{fig:ope}). Across the four models at $N=14,16,18$ the reconstructed estimate exceeds the Hamiltonian value by $0.68$--$1.01\%$ in $\cF$ and $0.77$--$1.05\%$ in $\cG$. In $\cC$ the difference changes sign between models. Using the input vacuum as in Appendix~\ref{app:mixing} makes it positive in all four models at $N=14$.

Including products of three density modes reduces the excess in $\cG$ to $0.64$--$0.69\%$ at $N=14$ across the four models.\footnote{We couple three density modes in the channels $x$ and $z$ with $j\le1$ to $L\le2$ using Clebsch--Gordan coefficients and act on $|0\rangle$. This adds $52$ vectors, leaving $76$ states after the Gram cutoff.}

\begin{table}[!htbp]
\centering\small\setlength{\tabcolsep}{2.3pt}
\begin{tabular}{@{}lrrrrrrrr@{}}
\toprule
 & \multicolumn{4}{c}{Unprojected} & \multicolumn{4}{c}{After selection or projection}\\
\cmidrule(lr){2-5}\cmidrule(l){6-9}
 & $H$ & $\cC$ & $\cG$ & $\cF$ & $H$ & $\cC$ & $\cG$ & $\cF$ \\
\midrule
\multicolumn{9}{@{}l}{$|f_{\sigma\sigma T}|$ for four models at $N=14$}\\
A & 0.255 & 0.279 & 0.360 & 0.349 & 0.305 & 0.313 & 0.314 & 0.314 \\
B & 0.222 & 0.291 & 0.386 & 0.379 & 0.387 & 0.413 & 0.420 & 0.420 \\
V2 & 0.265 & 0.301 & 0.393 & 0.384 & 0.366 & 0.378 & 0.384 & 0.384 \\
MV & 0.280 & 0.283 & 0.360 & 0.351 & 0.296 & 0.297 & 0.297 & 0.297 \\
\midrule
\multicolumn{9}{@{}l}{$|f_{\epsilon\epsilon T}|$ for model A at the indicated $N$}\\
14 & 1.069 & 1.223 & 1.429 & 1.403 & 1.229 & 1.335 & 1.283 & 1.291 \\
16 & 1.073 & 1.235 & 1.402 & 1.386 & 1.208 & 1.307 & 1.256 & 1.260 \\
18 & 1.073 & 1.251 & 1.379 & 1.369 & 1.190 & 1.285 & 1.234 & 1.237 \\
\bottomrule
\end{tabular}
\caption{Ising stress-tensor estimates from ED at $N=14$ and DMRG at $N=16,18$. The first four numerical columns use $|T_H\rangle$ and $|T_{\rm rec}\rangle$, and the last four use $|T_{\rm sel}\rangle$ and $|T_{\rm proj}\rangle$. Selection and projection use the same hemisphere operator for a given model and size.}
\label{tab:isingmodels}
\end{table}

At $N=14$ the Hamiltonian gap between $T$ and $\partial^2\epsilon$ ranges from $0.35$ to $0.40$ across the four models in units with $\Delta_T=3$. The difference between unprojected and Hamiltonian estimates of $|f_{\sigma\sigma T}|$ varies considerably between models (Table~\ref{tab:isingmodels}). Projection brings the reconstructions close together in each model. In model B the squared overlap of $|\zeta_{\rm rec}\rangle$ with $|\partial^2\epsilon_H\rangle$ is smallest, about $0.86$ in all three schemes. Projection in $\cF$ increases the weight of this Hamiltonian descendant from $0.081$ to $0.133$, compared with $0.089$ in $|T_{\rm sel}\rangle$.

In model A at $N=14,16,18$ the projected estimates of $|f_{\epsilon\epsilon T}|$ exceed the selected Hamiltonian estimate by about $4$--$5\%$ in $\cG$ and $\cF$ and roughly twice as much in $\cC$ (Table~\ref{tab:isingmodels}).

We repeat the DMRG calculation at $p_{\min}=10^{-14}$ and $10^{-12}$ with $\chi=1600,2000$ at $N=16,18$, respectively, for all four models including A. In $\cC$ at $N=18$ the unprojected stress-tensor discrepancies from $H$ shift by up to $22$ percentage points in V2 and $54$ in B. The reconstructed descendant loses its identification with $|\partial^2\epsilon_H\rangle$ in these cases, so we omit these $\cC$ estimates from the accompanying data. At both sizes the shifts are below three points in $\cG$ and four in $\cF$.

\subsection{The \texorpdfstring{$O(2)$}{O(2)} Wilson--Fisher CFT}\label{app:o2}

We study the three-flavor model at $U=0.270$ with the critical field tuned at each $N$.\footnote{The field $h$ multiplies $(c^0)^\dagger c^0$ in the Hamiltonian of Ref.~\cite{Guo:2025odn}. We tune it so that $(E_\phi-E_0)/(E_{\partial\phi}-E_0)=\Delta_\phi/(1+\Delta_\phi)$ with the bootstrap value $\Delta_\phi=0.519088$ \cite{Chester:2019ifh}, which gives $h=-0.085266$, $-0.085004$, $-0.084795$, $-0.084625$ and $-0.084485$ at $N=8,9,10,11,12$, respectively. The Gaussian model of Appendix~\ref{app:free}, at $U=0.148$, is tuned by the same condition with $\Delta_\phi=1/2$.} We use ED through $N=11$ and DMRG at $N=12$. The symmetry sectors are labeled by angular momentum, the $U(1)$ charge $Q$ and, at $Q=0$, the reflection exchanging $c^+$ and $c^-$.

For $O(2)$ and the free scalar the products in Eq.~\eqref{eq:basis} use $(c^0)^\dagger c^0$, $n^\pm$ and $(c^\pm)^\dagger c^\mp$. The Gram cutoff leaves $46$, $36$ and $27$ states at charges $0$, $1$ and $2$.

The charge-one density used for the current in Eq.~\eqref{eq:current} also connects $\phi$ to the singlet scalar $s$, the charge-two scalar $t$ and the stress tensor. The corresponding ratios are
\begin{equation}\label{eq:opeo2}
\begin{aligned}
f_{\phi\bar\phi s}(N)&=\frac{\langle\phi|n^+_{00}|s\rangle}{\langle\phi|n^+_{00}|0_r\rangle},\\
f_{\phi\phi\bar t}(N)&=\frac{\langle t|n^+_{00}|\phi\rangle}{\langle\phi|n^+_{00}|0_r\rangle},\\
f_{\phi\bar\phi T}(N)&=\sqrt{\frac{15}{8}}\frac{\langle\phi|n^+_{20}|T\rangle}{\langle\phi|n^+_{00}|0_r\rangle}.
\end{aligned}
\end{equation}
For $f_{ssT}$ we use the second ratio in Eq.~\eqref{eq:even} with $s$ in place of $\epsilon$ and the singlet density $n^s$, built from $(c^0)^\dagger c^0$, in place of $n^x$.

The spin factors in Eqs.~\eqref{eq:current} and \eqref{eq:opeo2} follow from the normalization of the density modes \cite{Hu:2023xak}. In these conventions the free complex scalar has $f_{\phi\bar\phi J}=1/\sqrt2$. For the Wilson--Fisher CFT we use the complex-field coefficients $f_{\phi\bar\phi s}$ and $f_{\phi\phi\bar t}$ of Ref.~\cite{Chester:2019ifh}.

The Ward identities give $f_{\phi\bar\phi J}=(2C_J/C_J^{\rm free})^{-1/2}$ and, in the conventions of Ref.~\cite{Hu:2023xak}, $f_{\phi\bar\phi T}=\Delta_\phi\sqrt{3/8}\,(2C_T/C_T^{\rm free})^{-1/2}$, with $\Delta_s$ replacing $\Delta_\phi$ for $f_{ssT}$. Here $C_J$ and $C_T$ are the central charges of Ref.~\cite{Chester:2019ifh} and the superscript $\rm free$ denotes their values for a free complex scalar.

At the sizes in Table~\ref{tab:o2} the two scalar coefficients lie below their bootstrap values in all three reconstructions. The current coefficient lies close to its bootstrap value and changes little with size. At $N=11$ the fidelities of $\phi,t,s$ and $J$ exceed $0.99$ in all three schemes.

In all three schemes we project out the approximate $\partial^2s$ of Eq.~\eqref{eq:desc} using $\partial s$ in place of $\partial\epsilon$ and $\mathcal B_z\propto(K_A-K_{\bar A})^{(1)}$ for the cap of $\lfloor N/2\rfloor$ orbitals. This gives the hemisphere operator at even $N$ and still annihilates the vacuum at odd $N$. Using $K_A^{(1)}$ alone, as for the free scalar, changes the projected $f_{\phi\bar\phi T}$ and $f_{ssT}$ by at most $1\%$ at $N=11$.

\begin{table*}[!tbp]
\centering\setlength{\tabcolsep}{7pt}
\begin{tabular}{@{}rlrrrrrrr@{}}
\toprule
 & & \multicolumn{3}{c}{Scalars and current} & \multicolumn{2}{c}{Unprojected} & \multicolumn{2}{c}{Projected} \\
\cmidrule(lr){3-5}\cmidrule(lr){6-7}\cmidrule(l){8-9}
$N$ & States & $|f_{\phi\bar\phi s}|$ & $|f_{\phi\phi\bar t}|$ & $|f_{\phi\bar\phi J}|$ & $|f_{\phi\bar\phi T}|$ & $|f_{ss T}|$ & $|f_{\phi\bar\phi T}|$ & $|f_{ss T}|$ \\
\midrule
10 & $H$ & 0.633 & 1.164 & 0.754 & 0.171 & 0.823 & 0.200 & 0.939 \\
 & $\cC$ & 0.639 & 1.170 & 0.751 & 0.202 & 1.068 & 0.202 & 1.067 \\
 & $\cG$ & 0.640 & 1.170 & 0.751 & 0.236 & 1.146 & 0.203 & 1.019 \\
 & $\cF$ & 0.637 & 1.168 & 0.752 & 0.229 & 1.144 & 0.203 & 1.046 \\
\addlinespace[2pt]
11 & $H$ & 0.637 & 1.168 & 0.754 & 0.176 & 0.831 & 0.204 & 0.934 \\
 & $\cC$ & 0.644 & 1.175 & 0.752 & 0.215 & 1.091 & 0.205 & 1.051 \\
 & $\cG$ & 0.645 & 1.175 & 0.751 & 0.247 & 1.145 & 0.207 & 0.999 \\
 & $\cF$ & 0.644 & 1.174 & 0.751 & 0.237 & 1.125 & 0.207 & 1.015 \\
\addlinespace[2pt]
12 & $H$ & 0.640 & 1.172 & 0.754 & 0.180 & 0.836 & $\cdots$ & $\cdots$ \\
 & $\cC$ & 0.649 & 1.179 & 0.755 & 0.198 & 0.978 & $\cdots$ & $\cdots$ \\
 & $\cG$ & 0.648 & 1.178 & 0.751 & 0.244 & 1.113 & $\cdots$ & $\cdots$ \\
 & $\cF$ & 0.648 & 1.178 & 0.752 & 0.241 & 1.102 & $\cdots$ & $\cdots$ \\
\addlinespace[2pt]
\midrule
\multicolumn{2}{l}{Bootstrap} & 0.687 & 1.213 & 0.744 & 0.231 & 0.674 & 0.231 & 0.674 \\
\bottomrule
\end{tabular}
\caption{$O(2)$ estimators at the largest ED sizes and at $N=12$ (DMRG). For the stress tensor the $H$ rows use the eigenstate and the selected state in the two blocks, respectively. We omit the projections at $N=12$. Continuum values follow Ref.~\cite{Chester:2019ifh}.}
\label{tab:o2}
\end{table*}

At $N=10,11$ projection brings the three estimates of $|f_{\phi\bar\phi T}|$ into close agreement. The corresponding estimates of $|f_{ssT}|$ exceed the selected Hamiltonian value by about $7$--$14\%$, compared with $30$--$40\%$ for the unprojected estimates relative to $|T_H\rangle$. Even the Hamiltonian estimates of $|f_{ssT}|$ remain far from the continuum value.

In the DMRG calculation at $N=12$ we use bond dimension $4000$ for the ground state and $2500$ for the Hamiltonian and trial states. We set $p_{\min}=10^{-10}$, above the truncation of the Schmidt spectrum. At $N=11$ the same change of floor shifts the unprojected entries in Table~\ref{tab:o2} by at most $0.015$.

\subsection{The \texorpdfstring{$O(3)$}{O(3)} Wilson--Fisher CFT}\label{app:o3}

For the four-flavor model of Sec.~\ref{sec:3d} we use ED through $N=9$ and DMRG at $N=10$. We set $U=0.264$ \cite{Guo:2025odn} and use the $O(2)$ tuning condition in ED. At $N=10$ we extrapolate the field from smaller sizes.\footnote{With the bootstrap value $\Delta_\phi=0.518942$ \cite{Chester:2020iyt} this gives $h=-0.097216$ and $-0.097091$ at $N=8$ and $9$. At $N=10$ we use $h=-0.096987$, the midpoint of three fits of the exact-diagonalization values at $N=6$--$9$, each with a constant plus either $1/N$ and $1/N^2$, $1/N^2$ and $1/N^3$, or a single free power of $N$. The fits span $-0.096982$ to $-0.096992$, and at the midpoint DMRG gives $\Delta_\phi$ within $0.05\%$ of the bootstrap value.}

\begin{table*}[!tbp]
\centering\small\setlength{\tabcolsep}{4.1pt}
\begin{tabular}{@{}llrrrrrrrrr@{}}
\toprule
 & & & \multicolumn{4}{c}{$N=9$ (ED)} & \multicolumn{4}{c}{$N=10$ (DMRG)} \\
\cmidrule(lr){4-7}\cmidrule(l){8-11}
Estimator & Probe & CFT & $H$ & $\cC$ & $\cG$ & $\cF$ & $H$ & $\cC$ & $\cG$ & $\cF$\\
\midrule
$|f_{\phi\phi s}|$ & $n^{\phi}$ & 0.524 & 0.454 & 0.471 & 0.463 & 0.460 & 0.458 & 0.466 & 0.466 & 0.466 \\
$|f_{\phi\phi t}|$ & $n^{\phi}$ & 1.010 & 0.960 & 0.970 & 0.965 & 0.964 & 0.965 & 0.970 & 0.969 & 0.969 \\
$|f_{\phi\phi t}|$ & $n^{t}$ & 1.010 & 1.397 & 1.399 & 1.393 & 1.399 & 1.358 & 1.357 & 1.354 & 1.356 \\
$|f_{ttt}|$ & $n^{t}$ & 0.866 & 1.277 & 1.283 & 1.277 & 1.284 & 1.235 & 1.239 & 1.237 & 1.238 \\
$|f_{tts}|$ & $n^{t}$ & 0.983 & 1.583 & 1.570 & 1.579 & 1.587 & 1.520 & 1.518 & 1.521 & 1.523 \\
$|f_{\phi\phi T}|$, unprojected & $n^{\phi}$ & 0.189 & 0.123 & 0.171 & 0.186 & 0.175 & 0.129 & 0.159 & 0.183 & 0.178 \\
$|f_{\phi\phi T}|$, projected & $n^{\phi}$ & 0.189 & 0.156 & 0.157 & 0.159 & 0.158 & --- & --- & --- & --- \\
$|f_{ttT}|$, unprojected & $n^{t}$ & 0.440 & 0.540 & 0.745 & 0.814 & 0.774 & 0.545 & 0.675 & 0.766 & 0.747 \\
$|f_{ttT}|$, projected & $n^{t}$ & 0.440 & 0.692 & 0.678 & 0.685 & 0.697 & --- & --- & --- & --- \\
$|f_{ssT}|$, unprojected & $n^{s}$ & 0.580 & 0.663 & 1.163 & 1.060 & 1.029 & 0.682 & 0.969 & 1.009 & 0.981 \\
$|f_{ssT}|$, projected & $n^{s}$ & 0.580 & 0.810 & 1.097 & 0.939 & 0.955 & --- & --- & --- & --- \\
\bottomrule
\end{tabular}
\caption{$O(3)$ estimates in the component convention of Eq.~\eqref{eq:opeo3}. Projected rows compare the reconstructed states with the selected Hamiltonian state. We omit projections at $N=10$. The continuum column uses Ref.~\cite{Chester:2020iyt}.}
\label{tab:o3}
\end{table*}

The two-density states use the singlet, vector and symmetric traceless bilinears of $c^0$ and $(c^1,c^2,c^3)$, leaving $51$--$97$ trial states per sector at $N=8$. In ED the trial space is closed under $O(3)$ and $\Drec$ commutes with the $O(3)$ Casimir to machine precision. Truncation of the matrix product states in DMRG preserves the symmetry only approximately. We diagonalize the Casimir in the trial space, assign each eigenvector to the nearest exact Casimir eigenvalue and diagonalize $\Drec$ within the resulting sectors.

Table~\ref{tab:o3} includes the two probes of Eq.~\eqref{eq:opeo3} and the singlet density $n^s$ built from $(c^0)^\dagger c^0$.\footnote{For the component $t_0$ of Sec.~\ref{sec:3d}, the conventions of Ref.~\cite{Chester:2020iyt} give $f_{\phi\phi t}=(2/\sqrt3)f^{\rm B}_{\phi\phi t}$, $f_{ttt}=f^{\rm B}_{ttt}/\sqrt3$, $f_{tts}=f^{\rm B}_{tts}$ and $f_{\phi\phi s}=f^{\rm B}_{\phi\phi s}$. The superscript B denotes the OPE coefficients of that reference. The stress-tensor values follow from the Ward identity as for $O(2)$, $f_{\mathcal O\mathcal OT}=\Delta_{\mathcal O}\sqrt{3/8}\,(3C_T/C_T^{\rm free})^{-1/2}$ for $\mathcal O=\phi,t,s$, where the dimensions and the central charge $C_T$ are those of Ref.~\cite{Chester:2020iyt} and $C_T^{\rm free}$ is the value for three free real scalars.}

In Hamiltonian states the ratio of the tensor to the vector estimate of $|f_{\phi\phi t}|$ decreases from $1.52$ at $N=8$ to $1.41$ at $N=10$. Scheme $\cF$ reproduces both estimates to within $0.5\%$ at all three sizes. All three schemes reproduce the large finite-size correction to $|f_{ttt}|$ with the tensor density.

At $N=8,9$ we use the same projection as for $O(2)$. The projected estimate of $|f_{ttT}|$ lies within $4\%$ of its selected value, whereas $|f_{ssT}|$ exceeds its selected value by $17$--$18\%$ in $\cF$ and still more in $\cC$.

We check the DMRG implementation at $N=8$ by repeating the $\cF$ reconstruction with bond dimension $1100$. For both $p_{\min}=10^{-10}$ and $10^{-14}$, each unprojected estimator in Table~\ref{tab:o3} agrees with ED at the same floor to within $0.04\%$. At $N=10$ we use bond dimension $2000$ for all states and $p_{\min}=10^{-10}$. We normalize each trial vector, discard symmetry projections of norm below $10^{-3}$ and retain Gram eigenvalues above $10^{-8}$ times the largest in each block.

At $N=10$ in $\cC$ and $\cG$, lowering the trial-state bond dimension to $1400$ changes the entries by at most $0.003$. The singlet channel is more sensitive to the floor. Lowering it to $10^{-12}$, below the smallest retained Schmidt weight of the largest cap in the three-cap reconstruction, changes $|f_{ssT}|$ by $0.060$, $0.014$ and $0.023$ in $\cC$, $\cG$ and $\cF$, respectively. Raising it to $10^{-8}$ produces a spurious low singlet in $\cC$.

For $N=6$ with $h=-0.097554$ the lowest spin-zero state in the internal tensor sector has fidelity $0.012$ in $\cC$ and $0.997$ in $\cF$. Selecting $t$ by energy alone at this size spoils both $\cC$ ratios in Eq.~\eqref{eq:opeo3}.

\subsection{The free complex scalar}\label{app:free}

In the free complex scalar CFT the stress tensor is exactly degenerate with $\partial^2s$, where $s=|\phi|^2$. This degeneracy provides a sensitive test of the projection in Sec.~\ref{sec:stress}. We use the Gaussian model of Ref.~\cite{Guo:2025odn} with two vector flavors and a singlet, tuned as described in Appendix~\ref{app:o2}.

For a free scalar the continuum modular Hamiltonian $K_A^{\rm CFT}$ contains a boundary term quadratic in the field \cite{Herzog:2016bhv}. This term is common to $A$ and $\bar A$ and cancels in $\widehat K_A^{\rm CFT}$. Its coefficient is proportional to the normal derivative of the weight in Eq.~\eqref{eq:CHM} at the edge. Since this derivative is the same for every cap, the rotation average gives a term proportional to the edge length. The three-cap combinations therefore cancel this term along with the leading UV contribution.

At $N=9$ and $11$ we construct $\mathcal B_z$ from the cap $A_{\lfloor N/2\rfloor}$. Its angular radius satisfies $\cos\theta=1/N$, so $\mathcal B_z|0\rangle$ vanishes only approximately. We project out the normalized spin-two part of $\mathcal B_z|\partial s_{\rm rec}\rangle$ as in Eq.~\eqref{eq:desc}. For the Hamiltonian comparison we take the eight lowest spin-two singlets. The lowest has weight near $0.7$ on the normalized spin-two part of $\mathcal B_z|\partial s_H\rangle$. We remove this direction and take the lowest eigenstate of $H$ in the remaining subspace.

\begin{table*}[!tbp]
\centering\small\setlength{\tabcolsep}{4.4pt}
\begin{tabular}{@{}lrrrrrrrrr@{}}
\toprule
 & & \multicolumn{4}{c}{$N=9$} & \multicolumn{4}{c}{$N=11$}\\
\cmidrule(lr){3-6}\cmidrule(l){7-10}
Estimator & Exact & $H$ & $\cC$ & $\cG$ & $\cF$ & $H$ & $\cC$ & $\cG$ & $\cF$\\
\midrule
$|f_{\phi\bar\phi s}|$ & 1 & 0.787 & 0.785 & 0.778 & 0.776 & 0.808 & 0.804 & 0.803 & 0.803 \\
$|f_{\phi\phi \bar t}|$ & 1.414 & 1.246 & 1.237 & 1.244 & 1.247 & 1.265 & 1.266 & 1.266 & 1.267 \\
$|f_{\phi\bar\phi J}|$ & 0.707 & 0.710 & 0.670 & 0.708 & 0.711 & 0.712 & 0.700 & 0.712 & 0.713 \\
$|f_{\phi\bar\phi T}|$, projected & 0.217 & 0.149 & 0.122 & 0.148 & 0.154 & 0.165 & 0.155 & 0.164 & 0.165 \\
$|f_{ssT}|$, projected & 0.433 & 0.497 & 0.338 & 0.483 & 0.484 & 0.489 & 0.446 & 0.491 & 0.500 \\
\bottomrule
\end{tabular}
\caption{Free complex scalar from ED. For the stress tensor the $H$ column uses the projected Hamiltonian state defined in the text. The current normalization is that of Eq.~\eqref{eq:current}.}
\label{tab:free}
\end{table*}

The scalar coefficients involving $s$ and $t=\phi^2$ remain far from their free values even in the Hamiltonian states at $N\le11$ (Table~\ref{tab:free}). Slow convergence is expected because the next operator after $\phi$ in the density expansion is $\phi s$. Its dimension $3/2$ is only one unit higher, so its contribution relative to $\phi$ falls off as $1/R$ [Eq.~\eqref{eq:density-expansion}].

At $N=11$ projection raises the fidelity of the scheme-$\cF$ stress tensor with its projected Hamiltonian counterpart from $0.628$ to $0.977$. The two projected estimates of $|f_{\phi\bar\phi T}|$ agree to three decimal places, although both remain well below the free value.

\subsection{The three-state Potts transition}\label{app:potts}

The three-state Potts transition is weakly first order \cite{Gorbenko:2018ncu,Zhou:2023qfi}. It allows us to test how well the reconstruction recovers matrix elements at finite size in a system that is only pseudo-critical. We use the three-color model of Ref.~\cite{Yang:2025wqn} at its best-conformal point, $V_1/V_0=0.2$ and $h/V_0=0.36$.

In the color basis the flavor matrices for $n^z$ and $n^x$ are $\mathrm{diag}(1,e^{2\pi\mathrm i/3},e^{-2\pi\mathrm i/3})$ and the cyclic shift plus its inverse, respectively. The transverse term is $-h\sum_mc_m^\dagger M^xc_m$. At equal pseudopotentials our Hamiltonian is twice that of Ref.~\cite{Yang:2025wqn}, accounting for the factor of two in the field.

In the $\mathbb Z_3$ Fourier basis of the colors, the order parameter $\sigma$ carries charge one and charge conjugation exchanges $\sigma$ and $\bar\sigma$. For the two-density states we use products of $n^z$, its conjugate and $n^x$. Together with the one-density states these give $32$ and $33$ states at charges $0$ and $1$, respectively. With $\sigma'$ the second charge-one scalar, the symmetry permits the estimators
\begin{equation*}
\begin{aligned}
|f_{\sigma\sigma\sigma}|&=\left|\frac{\langle\bar\sigma|n^z_{00}|\sigma\rangle}{\langle\sigma|n^z_{00}|0_r\rangle}\right|,\\
|f_{\sigma'\bar\sigma\epsilon}|&=\left|\frac{\langle\sigma'|n^z_{00}|\epsilon\rangle}{\langle\sigma|n^z_{00}|0_r\rangle}\right|.
\end{aligned}
\end{equation*}
The other two estimators in Table~\ref{tab:potts} follow Eq.~\eqref{eq:opeo2} with $(\phi,s,n^+)$ replaced by $(\sigma,\epsilon,n^z)$.

We use ED at $N=10,11$ and DMRG with bond dimensions $1500,2000$ at $N=12,13$, respectively, for all states. In DMRG we take $p_{\min}=10^{-10}$. At $N=11$ this floor changes the first three rows of Table~\ref{tab:potts} by at most $0.010$.

\begin{table*}[!tbp]
\centering\small\setlength{\tabcolsep}{4pt}
\begin{tabular}{@{}lrrrrrrrrr@{}}
\toprule
 & & \multicolumn{4}{c}{$N=11$ (ED)} & \multicolumn{4}{c}{$N=13$ (DMRG)}\\
\cmidrule(lr){3-6}\cmidrule(l){7-10}
Estimator & Ref.~\cite{Yang:2025wqn} & $H$ & $\cC$ & $\cG$ & $\cF$ & $H$ & $\cC$ & $\cG$ & $\cF$\\
\midrule
$|f_{\sigma\bar\sigma\epsilon}|$ & 1.118 & 1.023 & 0.996 & 1.019 & 1.013 & 1.046 & 1.017 & 1.039 & 1.036 \\
$|f_{\sigma\sigma\sigma}|$ & --- & 1.168 & 1.135 & 1.155 & 1.148 & 1.191 & 1.152 & 1.177 & 1.171 \\
$|f_{\sigma'\bar\sigma\epsilon}|$ & 0.740 & 0.972 & 0.771 & 0.812 & 0.801 & 1.006 & 0.794 & 0.825 & 0.823 \\
$|f_{\sigma\bar\sigma T}|$, projected & --- & 0.142 & 0.254 & 0.260 & 0.260 & 0.155 & --- & --- & --- \\
\bottomrule
\end{tabular}
\caption{Three-state Potts estimates at the largest ED and DMRG sizes. The reference values are extrapolated Hamiltonian estimates. The last row compares the Hamiltonian eigenstate with projected reconstructions where available.}
\label{tab:potts}
\end{table*}

At $N=10$--$13$ both $\cG$ and $\cF$ reproduce the Hamiltonian estimates of $|f_{\sigma\bar\sigma\epsilon}|$ and $|f_{\sigma\sigma\sigma}|$ to within $2\%$. Table~\ref{tab:potts} gives the results at the largest ED and DMRG sizes. For the excited scalar $\sigma'$, the estimate of $|f_{\sigma'\bar\sigma\epsilon}|$ falls about $16$--$18\%$ below its Hamiltonian value in these schemes and about $21\%$ in $\cC$. This underestimate partly cancels the excess of the finite-size Hamiltonian value over the extrapolated reference, accounting for the apparent agreement with the latter.

At the ED sizes we project out the approximate descendant using the vector component of $K_{\lfloor N/2\rfloor}$ as for the free scalar. The three projected estimates nearly coincide yet remain almost twice the value obtained with $|T_H\rangle$. Since the Hamiltonian state is unprojected, this comparison alone cannot tell us how much of the discrepancy is due to the reconstruction.

A related difficulty arises in the neutral sector. At $N=8$ including all nine color bilinears in the two-density states raises the weight of $|\epsilon'_H\rangle$, the second excited singlet, in the trial space from $0.72$ to $0.996$. The enlarged space can thus represent $|\epsilon'_H\rangle$ accurately. Yet the next reconstructed singlet above $\epsilon$ in $\cG$ has squared overlap only $0.016$ with this state.

\section{The five-dimensional free scalar on the fuzzy four-sphere}\label{app:s4}

The fuzzy four-sphere lets us test how much a single cap can recover when the leading edge term remains in $\Drec$. For a two-flavor model approximating the five-dimensional (5D) free scalar $\Phi$, the low-lying singlets have high fidelities, yet the odd-density estimates exceed their Hamiltonian counterparts by several percent. The scalar gap is also compressed relative to the first descendant spacing.

\subsection{Model and polar caps}

For fermions of $\mathrm{SU}(2)$ isospin $I/2$ in a background of instanton number one on $S^4$, the lowest Landau level is the representation $\mathrm{Sym}^I\mathbb C^4$ of $\mathrm{Sp}(4)\cong\mathrm{Spin}(5)$, with $\binom{I+3}{3}$ orbitals \cite{Zhang:2001xs,Hasebe:2010vp}. We label $\mathrm{Sp}(4)$ representations by their Dynkin labels, with $(1,0)$ the four-dimensional spinor and $(0,1)$ the five-dimensional vector, so the lowest Landau level is $(I,0)$.

At half filling and $I=2$ we couple fermions of opposite flavors with pseudopotentials $1$, $0.011$ and $1.6$ in the two-particle channels $(4,0)$, $(2,1)$ and $(2,0)$, and zero in the remaining channels $(0,2)$, $(0,1)$ and $(0,0)$. We use the normalization of Appendix~\ref{app:isingmodels}, with $P_{\mathcal R}$ now projecting onto the $\mathrm{Sp}(4)$ representation $\mathcal R$. The interaction in Ref.~\cite{Qian:2026fbx} couples fermions of the same flavor. Following Ref.~\cite{Lee:2026oeq}, we set the transverse field to $h=5.454$ by imposing the free-scalar condition $(E_\Phi-E_0)/(E_{\partial\Phi}-E_\Phi)=3/2$. Here $E_0$, $E_\Phi$ and $E_{\partial\Phi}$ are the Hamiltonian energies of the vacuum, $\Phi$ and $\partial\Phi$, respectively.

The stabilizer of a point of $S^4$ is $\mathrm{Spin}(4)\cong\mathrm{SU}(2)\times\mathrm{SU}(2)$, which acts on two symplectic planes of $\mathbb C^4$. Under this subgroup the orbital space decomposes into latitude levels $\eta=0,\dots,I$. Level $\eta$ contains $(\eta+1)(I-\eta+1)$ orbitals with projected polar coordinate proportional to $2\eta-I$. We form a polar cap from the northernmost levels and match its fraction of orbitals to its fraction of volume.

At $I=2$ the three levels contain $3,4,3$ orbitals from north to south. Only the top level, with $\cos\theta=0.273$, forms a nonempty cap containing at most half the orbitals. We impose this restriction throughout the appendix. It leaves two caps at $I=3$ and $4$, and three at $I=5$.

In principle we could use the full modular Hamiltonian at $I=2$. The seven-orbital complement has a reduced density matrix of rank at most $2^6$ in a Fock space of dimension $2^{14}$. Its modular Hamiltonian would therefore depend on the prescription for the large kernel discussed in Sec.~\ref{sec:fullmod}. We have not tested this construction on $S^4$.

The edge of a polar cap on $S^4$ is a three-sphere of radius $\sin\theta$. Its area is proportional to $\sin^3\theta$ and its integrated mean curvature to $\sin^2\theta\cos\theta$. The integrated quadratic curvature invariants are combinations of $\sin^3\theta$ and $\sin\theta$. These functions replace $|\partial A|$, $\cC$ and $\cG$ in Eq.~\eqref{eq:expansion}, so analogues of schemes $\cC$ and $\cG$ exist once enough caps are available.

\subsection{Free scalar singlets and OPE coefficients}\label{app:s4singlet}

For the top-level cap at $I=2$ we retain the continuum normalization of the rotation average,
\begin{equation}\label{eq:Drec5}
\begin{gathered}
\Drec=\frac{\Kbar}{\mathcal V_{S^4}(\theta)},\\
\mathcal V_{S^4}(\theta)=\frac{3}{4\pi\sin\theta}\int_A d\Omega\,(\cos\theta'-\cos\theta),
\end{gathered}
\end{equation}
where $\theta'$ is the polar angle from the cap axis and $\mathcal V_{S^4}$ is the analogue of $\mathcal V$ on the unit four-sphere. Between $\mathrm{Spin}(5)$ singlets the matrix elements of $\Kbar$ equal those of the unaveraged $K_A$. The cap density matrix has ten exact zero eigenvalues, five each at cap occupations two and four. At each occupation they form a spin-two multiplet of one $\mathrm{SU}(2)$ factor. We regulate them as in Eq.~\eqref{eq:Kmps}. Varying $p_{\min}$ from $10^{-12}$ to $10^{-16}$ changes the singlet results below by less than $1\%$.

We construct the singlets by acting with density modes on the ground state. Let $n^a_{\mathcal R q}$ denote the modes in the harmonic $\mathcal R$ of $S^4$, with $q$ labeling an orthonormal basis and $M^a$ the Ising flavor matrices of Sec.~\ref{sec:trial}. We write $n^a_{00}$ for the invariant mode.

In addition to the vacuum, the trial space contains $n^a_{00}|0\rangle$, $n^a_{00}n^b_{00}|0\rangle$ and $\sum_q(n^a_{\mathcal R q})^\dagger n^b_{\mathcal R q}|0\rangle$ for $\mathcal R=(0,1),(0,2)$, with all four flavor channels. We form the three-density states by acting on the two-density states with $n^{a'}_{00}$ for an independent flavor label $a'$. In each $\mathbb Z_2$ flavor-flip sector we keep singular values of the trial-vector matrix exceeding $10^{-8}$ times the largest.

The three-density states are important for $\Phi^3$. Without them the trial space contains only $76\%$ of the weight of $|\Phi^3_H\rangle$. With them the weights of the Hamiltonian vacuum, $\Phi$, $\Phi^2$ and $\Phi^3$ all exceed $0.99999$. The reconstruction in this space agrees to four decimal places with the calculation of $\Drec$ on all $46$ singlets of the model.

We use the scalar ratios in Eqs.~\eqref{eq:ope}, \eqref{eq:even-scalar} and \eqref{eq:even} with $\Phi$ and $\Phi^2$ replacing $\sigma$ and $\epsilon$. The odd density also connects $\Phi^2$ to $\Phi^3$, giving
\begin{equation}
 f_{\Phi\Phi^2\Phi^3}=
 \frac{\langle\Phi^2|n^z_{00}|\Phi^3\rangle}
 {\langle0_r|n^z_{00}|\Phi\rangle}.
\end{equation}

\begin{table}[!htbp]
\centering\setlength{\tabcolsep}{4pt}
\begin{tabular}{@{}lrrrr@{}}
\toprule
Quantity & Free & $H$ & $\Drec$ & $\Drec$, input $|0\rangle$ \\
\midrule
$|f_{\Phi\Phi\Phi^2}|$ & 1.414 & 1.265 & 1.311 & 1.150 \\
$|f_{\Phi\Phi^2\Phi^3}|$ & 1.732 & 1.378 & 1.480 & 1.371 \\
$|f^{(x)}_{\Phi\Phi\Phi^2}|$ & 1.414 & 4.49 & 7.23 & 3.39 \\
$|f_{\Phi^2\Phi^2\Phi^2}|$ & 2.828 & 8.85 & 14.38 & 6.91 \\
\midrule
$\Delta_{\Phi^2}/\Delta_\Phi$ & 2 & 2.10 & 2.01 & 2.05 \\
$\Delta_{\Phi^3}/\Delta_\Phi$ & 3 & 3.31 & 3.04 & 3.13 \\
\bottomrule
\end{tabular}
\caption{Free scalar at $I=2$ (ED). The first two rows use $n^z$ and the next two $n^x$. Free denotes the continuum values. The last column fixes the vacuum to $|0\rangle$, rediagonalizes the even sector orthogonal to it and measures gaps from $\langle0|\Drec|0\rangle$.}
\label{tab:s4main}
\end{table}

The reconstructed vacuum, $\Phi$, $\Phi^2$ and $\Phi^3$ have fidelities $0.984$, $0.986$, $0.966$ and $0.943$, respectively. The ratios of scalar gaps in Table~\ref{tab:s4main} lie closer to their free-field values in the reconstruction than in $H$. Both odd-density OPE estimates exceed the Hamiltonian values.

To isolate the dependence on the vacuum prescription, we fix the vacuum to $|0\rangle$ and rediagonalize the even sector orthogonal to it. Of the three excitations only $\Phi^2$ changes, with its fidelity decreasing to $0.963$. This brings $|f_{\Phi\Phi^2\Phi^3}|$ close to its Hamiltonian value and moves $|f_{\Phi\Phi\Phi^2}|$ farther from its Hamiltonian value.

The high fidelity of the reconstructed $\Phi$ still allows admixtures with amplitudes near $0.1$. The dominant one is $\Phi^3$, whose matrix element $\langle\Phi^3|n^z_{00}|\Phi^2\rangle$ is comparable to $\langle0|n^z_{00}|\Phi\rangle$. A first-order estimate gives a shift of order $10\%$ in $f_{\Phi\Phi\Phi^2}$. Changing the vacuum prescription shifts the estimate in the opposite direction by a comparable amount.\footnote{To first order an admixture of $\Phi^3$ changes $f_{\Phi\Phi\Phi^2}$ by its amplitude times $(\langle\Phi^3|n^z_{00}|\Phi^2\rangle-f_{\Phi\Phi\Phi^2}\langle0|n^z_{00}|\Phi^3\rangle)/\langle0|n^z_{00}|\Phi\rangle\approx1.4$ in Hamiltonian states, where the second term, from the denominator, contributes less than $1\%$. The last two columns of Table~\ref{tab:s4main} differ in the vacuum and in $\Phi^2$, reconstructed again orthogonal to $|0\rangle$. Replacing only the reconstructed vacuum by the input vacuum lowers $f_{\Phi\Phi\Phi^2}$ by about three fifths of their difference, past the Hamiltonian value.}

The even-density estimates in Table~\ref{tab:s4main} are already about three times the free values in Hamiltonian states. Their strong dependence on the vacuum prescription makes them less useful than the odd-density ratios for comparing the two sets of states at this size.

\subsection{Free scalar spectrum and descendant tests}\label{app:s4spectrum}

To include spinning descendants we build a separate basis of complete $\mathrm{Spin}(5)$ multiplets from Hamiltonian eigenstates. We still obtain $K_A$ from the ground state. Starting with the lowest $400$ states of $H$ with zero Cartan weight, we generate the multiplets in the representations $(0,n)$ with $n\le3$ and in the fiber representations listed in Table~\ref{tab:s4spec}. We align copies of each representation using the intertwiner determined by the $\mathrm{Spin}(5)$ generators, with residuals below $10^{-7}$, and average over complete multiplets. In this basis the reconstructed ratios $\Delta_{\Phi^2}/\Delta_\Phi$ and $\Delta_{\Phi^3}/\Delta_\Phi$ agree with those of Table~\ref{tab:s4main} to within $1\%$.

The last three rows of Table~\ref{tab:s4spec} arise because the one-body excitations span $(I,0)\otimes(I,0)$. At $I=2$ this product contains $(2,0)$, $(2,1)$ and $(4,0)$ in addition to the harmonics $(0,n)$ of $S^4$. The three additional representations describe modes along the $\mathbb{CP}^1$ fiber of $\mathbb{CP}^3\to S^4$, a familiar feature of the fuzzy four-sphere \cite{Medina:2002pc,Lee:2026oeq}. The lowest fiber states are nearly degenerate with $\partial\Phi$ and $\partial^2\Phi$ in $H$. They lie in other $\mathrm{Spin}(5)$ representations, so they do not mix with the descendants, and their reconstructed states have fidelities above $0.99$.

\begin{table}[!htbp]
\centering\setlength{\tabcolsep}{7pt}
\begin{tabular}{@{}lrrrrr@{}}
\toprule
State & Free & $H$ & $\Drec$ & $F_\alpha$ & $F_{\mathcal B}$ \\
\midrule
$\Phi$ & 1.5 & 1.50 & 0.98 & 0.987 & -- \\
$\partial\Phi$ & 2.5 & 2.50 & 1.98 & 0.992 & 0.989 \\
$\Phi^2$ & 3 & 3.15 & 1.98 & 0.974 & -- \\
$\partial^2\Phi$ & 3.5 & 2.92 & 2.39 & 0.991 & 0.998 \\
$\partial\Phi^2$ & 4 & 4.23 & 2.99 & 0.908 & 0.999 \\
$\Phi^3$ & 4.5 & 4.97 & 3.00 & 0.959 & -- \\
$\Phi^4$ & 6 & 6.98 & 4.05 & 0.992 & -- \\
\midrule
Fiber $(2,0)$ & -- & 2.50 & 1.69 & 0.993 & -- \\
Fiber $(2,1)$ & -- & 2.92 & 2.35 & 0.993 & -- \\
Fiber $(4,0)$ & -- & 2.91 & 2.53 & 0.995 & -- \\
\bottomrule
\end{tabular}

\caption{Selected 5D levels at $I=2$ (ED). Here the trial space for $\Drec$ is built from the lowest $400$ zero-Cartan-weight eigenstates of $H$ and their $\mathrm{Spin}(5)$ multiplets. We set $\Delta_{\partial\Phi}-\Delta_\Phi=1$ separately for $H$ and $\Drec$ because the free stress tensor is degenerate with $\partial^2\Phi^2$. Free gives exact dimensions. $F_{\mathcal B}$ tests descendant assignments. The last three rows are fiber multiplets. We omit the even singlet $\Box\Phi^2$ between $\Phi^2$ and $\Phi^4$.}
\label{tab:s4spec}
\end{table}

We test the descendant assignments with the $\mathrm{Spin}(5)$ analogue of $\mathcal B_z$ in Sec.~\ref{sec:stress}. Let $\mathcal B_5$ be the $(0,1)$ component of $K_A$, with the subscript referring to the cap axis. The weight multiplying $T_{00}$ in the continuum modular Hamiltonian depends only on the polar angle. Apart from edge terms, $\mathcal B_5$ is therefore proportional to the sum of the translation and special conformal generators along the cap axis.

For multiplets $\alpha$ and $\beta$ with $\beta\subset(0,1)\otimes\alpha$, the Wigner--Eckart theorem reduces $\mathcal B_5$ between them to a matrix $\mathcal B_{\beta\alpha}$. We normalize $\mathcal B_{\beta\alpha}|\alpha_{\rm rec}\rangle$ in the reconstructed $\beta$ sector and denote its fidelity with the lowest state in that sector by $F_{\mathcal B}$. The values $F_{\mathcal B}\ge0.989$ in Table~\ref{tab:s4spec} support the identification of $\partial\Phi$, $\partial\Phi^2$ and $\partial^2\Phi$ as descendants of $\Phi$, $\Phi^2$ and $\partial\Phi$, respectively.

The even $(0,2)$ sector is more crowded. In the free theory $T$ and $\partial^2\Phi^2$ are degenerate. Two fiber quanta can also contribute near $\Delta=5$ since $(2,0)\otimes(2,0)\supset(0,2)$. In $H$ we find four levels between $4.5$ and $5.5$. The $(0,2)$ component of $\mathcal B_5|\partial\Phi^2_{\rm rec}\rangle$ has substantial weight on several of these levels. After projecting it out, the lowest reconstructed state remains mixed. We therefore omit the stress-tensor estimator.

The first descendant gap in $\Drec$ is $3.25$ before calibration, compared with $1$ in the CFT. In units of this gap the reconstructed $\Delta_\Phi$ is $0.98$, well below the value $1.50$ in $H$ fixed by tuning the transverse field. The next gap, from $\partial\Phi$ to $\partial^2\Phi$, is about $0.4$ in both calibrated spectra, compared with $1$ in the CFT. This second discrepancy is already present in the $I=2$ Hamiltonian.

\subsection{Effect of the orbital cut}

To test whether a single cap produces a similar distortion in three dimensions, we take three of the ten orbitals of the fuzzy two-sphere in Ising model A. This is the same fraction as for the top level at $I=2$. In units of $\Delta_{\partial\sigma}-\Delta_\sigma$ the single cap gives $\Delta_\sigma=1.02$, compared with $0.53$ in $H$. The caps $l=4$ and $5$ give $0.87$ and $0.78$ separately and $0.51$ when combined to cancel the edge term. Thus the single-cap distortion has opposite signs in three and five dimensions.

To isolate the effect of the orbital cut, we compare two regularizations of the conformally coupled free scalar on $\mathbb R\times S^4$. For the band-limited field we keep the harmonics $(0,n)$ with $n\le I$, the range reached by the density modes.

In each representation of the stabilizer $\mathrm{Spin}(4)$ we diagonalize the projected polar coordinate and form the cap from eigenvectors above a threshold. The invariant sector has $I+1$ eigenvectors, one per latitude level. A change in threshold can leave the invariant modes unchanged while adding spinning modes that affect the $\partial\Phi$ level. We place the threshold midway between the last retained and first excluded invariant eigenvalues.

We fix the angle by equating the volume fraction of the cap to the total squared overlap of the constant mode with its retained invariant eigenvectors. For the sharp cut we use $360$ equal polar cells and round these angles to the nearest cell boundary.

For each cut we use symplectic diagonalization of the vacuum covariance matrix restricted to the cap. We floor the symplectic eigenvalues $\nu$ at $1/2+10^{-14}$ and assign each mode the modular energy $\log[(2\nu+1)/(2\nu-1)]$. We transform the quadratic modular Hamiltonian back to the normal modes of the full sphere and average its coefficients over each $(0,n)$ multiplet. These multiplets are exact for the band-limited field and approximate on the polar grid.

For each mode in the $(0,n)$ multiplet, the contribution to $\Drec$ in Eq.~\eqref{eq:Drec5} is quadratic in the canonical coordinate and momentum. Its excitation energy $\omega_n$ is twice the geometric mean of the coefficients of their squares. In units of the first descendant gap this gives $\Delta_\Phi=\omega_0/(\omega_1-\omega_0)$.

At $I=2$, $3$ and $4$ we retain one, one and two invariant eigenvectors, respectively. The resulting $\Delta_\Phi$ values of $0.60$, $0.71$ and $0.90$ lie below the free value $3/2$, as does the fuzzy four-sphere result $0.98$. The sharp caps give $3.0$--$5.2$.

For the sharp caps the uncanceled edge term is the boundary term in $\Phi^2$ of the modular Hamiltonian of a conformally coupled scalar~\cite{Herzog:2016bhv}. Its rotation average is proportional to the integral of $\Phi^2$ over the sphere and therefore raises the squares of the uncalibrated $\Phi$ and $\partial\Phi$ levels by the same amount. On the polar grid the two shifts agree to within $10^{-3}$, and their difference vanishes as the grid is refined.

Compared with the sharp caps, the band limit keeps the uncalibrated $\Phi$ level within $5\%$ and raises the uncalibrated $\partial\Phi$ level by a factor of $1.5$--$2.1$. In this control the edge term alone therefore inflates $\Delta_\Phi$, and the band limit produces the compression.

On $S^2$, keeping angular momenta below $N$ for $N=9$--$12$, caps of three or four invariant eigenvectors give $1.2$--$1.6$ against the free value $0.5$, the sign found on the fuzzy sphere. The opposite signs in three and five dimensions thus already arise in a free field cut by latitude.

\subsection{Preliminary two-cap test at \texorpdfstring{$I=3$}{I=3}}

Two distinct caps no larger than a hemisphere first become available at $I=3$. We can now cancel the edge area term and test the normalization fixed by the cap geometry. In the single-cap comparison we measured the scalar gap in units of the first descendant spacing. Here we use the uncalibrated gap above the vacuum.

Exact diagonalization is impractical at $I=3$. We use DMRG ground states of a separate $I=3$ model with local two-body couplings.\footnote{It is model A of Ref.~\cite{Lee:2026oeq}, which couples the two flavors through contact interactions of pairs with isospin $1$, $2$ and $3$, with weights $2$, $0.38$ and $1$, and through a density interaction containing the Laplacian, with weight $0.163$, in the normalization defined there.} A calculation at bond dimension $800$ places the free-scalar condition near the transverse field $h=4.5$, which we use for the two-cap test. The orbitals are ordered by latitude so that both caps are contiguous.

The ground state has yet to converge between bond dimensions $256$ and $2048$. The hemisphere Schmidt spectrum fills the bond, its low-lying entanglement levels still shift by about $0.1$ per doubling and the maximum truncation error remains above $10^{-3}$.

With the coefficient of the bulk term set to unity, we obtain $\Delta_\Phi=0.53$--$0.59$ in a trial space of uniform density modes.\footnote{The trial states are $|0\rangle$ and the products of the uniform modes $n^a_{00}$ labeled $x$, $xx$, $zz$, $yy$, $zy$ in the $\mathbb Z_2$-even sector and $z$, $y$, $xz$, $xy$, $zzz$ in the odd sector. At $I=2$ they reproduce the reconstruction in the $16$ lowest singlet Hamiltonian eigenstates of each $\mathbb Z_2$ sector to $0.4\%$. Increasing the ground-state bond dimension from $1024$ to $2048$ shifts the estimate by $0.04$. Doubling the trial-state bond dimension shifts it by less than $0.03$. Replacing $p_{\min}=10^{-14}$ by the smallest retained Schmidt weight changes it by $2$--$3\%$.} The dependence on bond dimension, compression and floor is small compared with the deficit. The uncertainty from the unconverged ground state remains unknown.

The band-limited free scalar with two caps gives an uncalibrated $\Delta_\Phi=1.35$ at $I=3$. Keeping the orbital subspaces fixed but recomputing the weights with the angle $64.8^\circ$ for the smaller cap from fuzzy-sphere orbital counting gives $1.88$. Neither choice reproduces the large deficit in the DMRG estimate. With the volume-based angles the free-field result approaches $3/2$ as $I$ increases.

\section{Exploratory extension to Yang--Lee theories}\label{app:yl}
\renewcommand{\arraystretch}{1}
\subsection{A bilinear construction in three dimensions}

The Yang--Lee CFT governs the edge singularity of the Ising model in an imaginary magnetic field \cite{Fisher:1978pf,Cardy:1985yy}. On the fuzzy sphere it is realized by adding an imaginary longitudinal field on the paramagnetic side of the Ising transition \cite{Fan:2025bhc,EliasMiro:2025msj,ArguelloCruz:2025zuq},
\begin{equation}
H_{\rm YL}=H+\mathrm i\lambda\sum_m c_m^\dagger\mathsf Zc_m,
\end{equation}
with $h=16$ and the pseudopotentials of Ising model A. Since $H_{\rm YL}$ is complex symmetric, we contract the right eigenvectors using the bilinear form given by transposition without complex conjugation. We normalize the right ground state by $\Psi^\top\Psi=1$. In the region studied here $\Psi^\dagger\Psi$ is of order $10^3$, so the distinction between bilinear and Hermitian normalization matters numerically.

The reduced transition matrix $\varrho_l=\Tr_{\bar A_l}\Psi\Psi^\top$ \cite{Nakata:2020luh} is complex symmetric and can have negative or complex eigenvalues. We define $K_l^{\rm mod}$ in its eigenbasis by assigning to each eigenvalue $p$ the modular energy
\begin{equation}\label{eq:ptlog}
\mathcal L(p)=\begin{cases}
-\log p_{\min},&|p|<p_{\min},\\
-\log|p|,&|p|\geq p_{\min},\ |\operatorname{Im}p|<10^{-6}|p|,\\
-\Log p,&\text{otherwise},
\end{cases}
\end{equation}
where $p_{\min}=10^{-10}$ and $\Log$ is the principal branch. For $p<0$ the prescription departs from every logarithm branch since $\exp[-\mathcal L(p)]=\max(|p|,p_{\min})\ne p$. Near the negative real axis the imaginary part jumps at the tolerance boundary where the prescription switches from the principal logarithm to its real part. The prescription thus introduces a dependence on the treatment of negative eigenvalues in addition to the choice of logarithm branch and floor.

We construct the trial states of Eq.~\eqref{eq:basis} using all four flavor channels and the pair ordering of Appendix~\ref{app:impl}. We include $n^0_{00}$ only in the one-density list. Within each spin sector we discard vectors of Hermitian norm at most $10^{-9}$ and normalize the rest to unit Hermitian norm. We then form the \emph{bilinear} Gram matrix. Its Takagi factorization, with a default relative singular-value cutoff of $10^{-4}$, gives a basis orthonormal in the bilinear form in exact arithmetic. To account for roundoff we retain the computed bilinear Gram matrix in the generalized eigenvalue problem for $\Drec$.

For every triple of caps drawn from $1,\ldots,N/2$ we construct $\Drec$ in scheme $\cC$ and order the levels in each spin sector by increasing real part. The two lowest scalars give $|0_{\rm rec}\rangle$ and $|\phi_{\rm rec}\rangle$. We set their bilinear self-overlaps to unity, as for the right eigenstates of $H_{\rm YL}$.

The Ising $\mathbb Z_2$ combined with complex conjugation is an antilinear symmetry of $H_{\rm YL}$, so the energies are real or occur in complex-conjugate pairs. To select cap triples with a real low-lying spectrum to numerical accuracy, we subtract the lowest scalar eigenvalue and take the first two excitations at each $L=0,1,2$. We set $\operatorname{Re}\Delta_T=3$ using the second spin-two level and retain the triple if all six levels satisfy $|\operatorname{Im}\Delta|<10^{-3}$.

For each retained triple we use the bilinear form in the ratio
\begin{equation}\label{eq:ylratio}
f_{\phi\phi\phi}=\frac{\langle\phi|n^z_{00}|\phi\rangle-\langle0_r|n^z_{00}|0_r\rangle}{\langle0_r|n^z_{00}|\phi\rangle},
\end{equation}
which is the analogue of $f_{\epsilon\epsilon\epsilon}$ in Eq.~\eqref{eq:even} with $n^z_{00}$ in place of $n^x_{00}$. The result is nearly imaginary, consistent with Yang--Lee conventions. We compare the median of its magnitude over the retained triples with the magnitude obtained from the two lowest scalar states of $H_{\rm YL}$.

\subsection{Coupling dependence and stability}

At each size we compare the two calculations at three values of $\lambda$, using the same ground state in each comparison (Table~\ref{tab:ylsame}). With $\operatorname{Re}\Delta_T=3$, the first coupling sets $\Delta_{\partial\phi}-\Delta_\phi\simeq1$ in $H$. The second imposes the same condition on the difference of the median reconstructed dimensions. The third lies near the exceptional point where the two lowest levels of $H$ merge.

\begin{table*}[!tbp]
\centering\setlength{\tabcolsep}{7pt}
\begin{tabular}{@{}crcrrr@{}}
\toprule
$N$ & $\lambda$ & Retained/total & $|f_H|$ & $\mathrm{median}\,|f_{\rm rec}|$ & $\mathrm{SD}_{\rm caps}$ \\
\midrule
8 & 9.75290 & 4/4 & 1.944 & 1.857 & 0.042 \\
 & 9.78470 & 4/4 & 1.993 & 1.974 & 0.038 \\
 & 9.78780 & 1/4 & 1.998 & 1.935 & --- \\
\addlinespace
10 & 9.49256 & 10/10 & 1.944 & 1.864 & 0.035 \\
 & 9.51339 & 10/10 & 1.986 & 1.945 & 0.032 \\
 & 9.52026 & 3/10 & 2.000 & 1.986 & 0.014 \\
\addlinespace
12 & 9.32260 & 10/20 & 1.954 & 1.881 & 0.036 \\
 & 9.33650 & 20/20 & 1.988 & 1.944 & 0.028 \\
 & 9.33900 & 17/20 & 1.995 & 1.963 & 0.022 \\
\addlinespace
14 & 9.19744 & 35/35 & 1.954 & 1.869 & 0.031 \\
 & 9.20949 & 32/35 & 1.990 & 1.943 & 0.022 \\
 & 9.21123 & 27/35 & 1.995 & 1.964 & 0.019 \\
\bottomrule
\end{tabular}

\caption{Three-dimensional Yang--Lee estimates from ED at matched couplings using $n^z_{00}$. The median and standard deviation $\mathrm{SD}_{\rm caps}$ refer to $|f_{\rm rec}|$ over the retained triples. The spread measures sensitivity to the choice of caps. A dash indicates a single retained triple.}
\label{tab:ylsame}
\end{table*}

The median of $|f_{\rm rec}|$ lies $0.7$--$4.5\%$ below $|f_H|$. Both the discrepancy and the set of retained triples depend on $\lambda$. At the coupling tuned to the reconstructed gap the discrepancy does not decrease from $N=10$ to $14$. Tuning the first descendant gap to unity separately in the two calculations gives closer OPE magnitudes for $N\geq10$, but changes the input ground state.

To test the stability of the reconstruction we vary the maximum angular momentum $j_{\max}$ of the density modes in the two-density states and the relative Takagi cutoff (Table~\ref{tab:ylbasis}). At the couplings used here the Hamiltonian states $\phi$, $\partial\phi$, $\Box\phi$, $\partial^2\phi$, $\partial\Box\phi$ and $T$ have Hermitian weights above $0.9997$ in the default trial space. At cutoff $10^{-4}$, raising $j_{\max}$ from $2$ to $3$ changes the descendant spacings only slightly.

\begin{table*}[!tbp]
\centering\setlength{\tabcolsep}{7pt}
\begin{tabular}{@{}crrrrrrrr@{}}
\toprule
$N$ & $j_{\max}$ & Cutoff & $\dim\cB$ & Retained/total & $\partial\phi-\phi$ & $\Box\phi-\phi$ & $\partial^2\phi-\phi$ & $\partial\Box\phi-\phi$ \\
\midrule
10 & 2 & $10^{-4}$ & 46 & 10/10 & 1.007 & 1.648 & 1.635 & 2.512 \\
 & 3 & $10^{-4}$ & 69 & 10/10 & 1.008 & 1.666 & 1.649 & 2.484 \\
 & 3 & $10^{-6}$ & 106 & 10/10 & 0.837 & 0.149 & 1.289 & 1.814 \\
\addlinespace
12 & 2 & $10^{-4}$ & 48 & 20/20 & 0.995 & 1.684 & 1.654 & 2.545 \\
 & 3 & $10^{-4}$ & 74 & 14/20 & 0.995 & 1.745 & 1.697 & 2.556 \\
 & 3 & $10^{-6}$ & 113 & 18/20 & 1.016 & 1.718 & 1.694 & 2.564 \\
\addlinespace
14 & 2 & $10^{-4}$ & 49 & 32/35 & 0.998 & 1.726 & 1.691 & 2.586 \\
 & 3 & $10^{-4}$ & 77 & 27/35 & 0.993 & 1.750 & 1.684 & 2.584 \\
 & 3 & $10^{-6}$ & 113 & 28/35 & 1.002 & 1.746 & 1.675 & 2.597 \\
\midrule
\multicolumn{5}{l}{CFT descendant spacings} & 1 & 2 & 2 & 3 \\
\bottomrule
\end{tabular}
\caption{Differences of median reconstructed dimensions at the second coupling of each size in Table~\ref{tab:ylsame} (ED). We calibrate each triple on $T$ before taking the median of each level over the retained triples. The trial space varies with the upper bound $j_{\max}$ on $j_1,j_2$ in Eq.~\eqref{eq:basis} and the relative Takagi cutoff. At $N=12$, $j_{\max}=3$ and cutoff $10^{-4}$, sensitivity to roundoff led to $14$ and $17$ retained triples out of $20$ in two runs.}
\label{tab:ylbasis}
\end{table*}

Lowering the cutoff to $10^{-6}$ at $j_{\max}=3$ admits nearly isotropic directions, for which the bilinear self-overlap is small compared with the squared Hermitian norm. At $N=10$ all ten triples still pass the reality test. Yet the spacing between $\phi$ and $\Box\phi$ collapses and the median of $|f_{\rm rec}|$ rises from $1.945$ in the default space to about $232$. For every triple the normalized squared Hermitian overlap between the reconstructed and input vacua falls below $0.18$. The reality test alone thus misses the instability in the matrix elements.

The enlarged spaces are also sensitive to roundoff at $N=12$. A relative perturbation of $10^{-13}$ in the Gram matrices changes the number of retained triples by up to four and the spacings by up to $0.03$. The default space is stable in this test. At $N=14$ all three rows are unchanged under relative perturbations of $10^{-11}$.

The bilinear eigenvalue problem is nonvariational. A large Hermitian weight in the trial space alone gives little information about its conditioning. Even in the default space the spacings above $\phi$ differ appreciably from their CFT values and approach them only slowly with $N$.

\subsection{The five-dimensional Yang--Lee model}\label{app:s4yl}

Adding an imaginary longitudinal field $\mathrm i\lambda\sum_m c_m^\dagger\mathsf Zc_m$ to the fuzzy four-sphere model at $I=2$ is intended to realize the 5D Yang--Lee CFT, the $\phi^3$ fixed point below six dimensions \cite{Fisher:1978pf,Gracey:2015tta}. With the same opposite-flavor interaction convention, we take the pseudopotentials $1$, $0.061$ and $1.862$ in the $(4,0)$, $(2,1)$ and $(2,0)$ channels of Appendix~\ref{app:s4} and the transverse field $h=8.913$ from the Yang--Lee point of Ref.~\cite{Qian:2026fbx}.

At the conformal-tower point $\lambda\simeq2.697$, the second excited singlet of $H$ satisfies $E_{\Box\phi}-E_\phi=2(E_{\partial\phi}-E_\phi)$. The exceptional point, where the two lowest levels merge and become complex, lies at $\lambda_{\rm EP}=3.49$. We therefore use the fields $\lambda_{\rm EP}/3$ and $2\lambda_{\rm EP}/3$, the conformal-tower point and $\lambda=3.2$ near the exceptional point.

For the top-level cap of Appendix~\ref{app:s4} we construct $K^{\rm mod}$ from the reduced transition matrix of the right ground state using Eq.~\eqref{eq:ptlog}. We build the singlet trial space of Appendix~\ref{app:s4singlet} on this state, omit the three-density states and use a Takagi cutoff of $10^{-4}$. This space already contains the three lowest Hamiltonian singlets with Hermitian weights above $0.9997$. In each calculation we form the gap ratio from the lowest three singlets and evaluate Eq.~\eqref{eq:ylratio} with $n^z_{00}$ and $n^x_{00}$ using the bilinear form \cite{ArguelloCruz:2025zuq}.

\begin{table}[!htbp]
\centering\setlength{\tabcolsep}{6pt}
\begin{tabular}{@{}r|rr|rr|rr@{}}
\toprule
 & \multicolumn{2}{c|}{Gap ratio} & \multicolumn{2}{c|}{$|f_{\phi\phi\phi}|$, $n^z_{00}$} & \multicolumn{2}{c}{$|f_{\phi\phi\phi}|$, $n^x_{00}$} \\
$\lambda$ & $H$ & $\Drec$ & $H$ & $\Drec$ & $H$ & $\Drec$ \\
\midrule
1.163 & 2.082 & 2.023 & 0.287 & 0.199 & 2.756 & 2.635 \\
2.327 & 2.168 & 2.090 & 0.684 & 0.485 & 1.600 & 1.380 \\
2.697 & 2.256 & 2.160 & 0.887 & 0.660 & 1.528 & 1.271 \\
3.2 & 2.708 & 2.898 & 1.371 & 1.426 & 1.651 & 1.588 \\
\bottomrule
\end{tabular}

\caption{Five-dimensional Yang--Lee estimates at $I=2$ (ED). The gap ratio is $(E_{\Box\phi}-E_0)/(E_\phi-E_0)$ for $H$ and the same ratio with $\Delta_{\alpha,\rm rec}$ in place of $E_\alpha$ for $\Drec$, using the three lowest singlet levels. The last four columns compare two density probes of the same coefficient.}
\label{tab:s4yl}
\end{table}

At the three fields away from the exceptional point the reconstructed ratio of singlet gaps agrees with its Hamiltonian value to within a few percent (Table~\ref{tab:s4yl}). The two densities give different estimates of $|f_{\phi\phi\phi}|$ even in Hamiltonian states. Comparing the states at fixed density, we find that the reconstructed magnitude falls below the Hamiltonian value by $4$--$17\%$ with $n^x_{00}$ and by $26$--$31\%$ with $n^z_{00}$.

Varying $p_{\min}$ from $10^{-8}$ to $10^{-12}$ changes every entry by less than $2\times10^{-3}$. Lowering the Takagi cutoff to $10^{-6}$ changes the entries at $\lambda=3.2$ by up to $7\%$ and produces a spurious level below the vacuum at $\lambda=2.697$. Near the exceptional point the right eigenvectors of $H$ also become nearly parallel and both Hermitian and bilinear overlaps lose their meaning as fidelities. The comparison there remains qualitative.

In both dimensions, matrix elements can be unstable even when the low-lying spectrum is real. The modified logarithm in Eq.~\eqref{eq:ptlog} introduces a prescription dependence absent for positive density matrices. A quantitative nonunitary reconstruction requires control of both effects.

\bibliography{refs}

\end{document}